\documentclass[a4paper,UKenglish,numberwithinsect]{lipics-v2021}
\newcommand{\prnodes}{94}
\newcommand{\prmatrix}{119}
\newcommand{\prorders}{128}
\newcommand{\prcq}{768}
\newcommand{\prscale}{32}
\newcommand{\prtilt}{15}
\newcommand{\proffset}{69}
\newcommand{\prspan}{82}
\newcommand{\prshift}{18}
\newcommand{\praccuracy}{18}
\newcommand{\prcoarse}{186}
\newcommand{\prfine}{93}
\newcommand{\prspreadBase}{1}
\newcommand{\prspreadSlope}{5}
\newcommand{\prspreadDiv}{8}
\newcommand{\prspreadPad}{20}

\usepackage{booktabs,xcolor}
\definecolor{ink}{RGB}{19,48,72}
\definecolor{teal}{RGB}{0,104,104}
\hypersetup{colorlinks=true,linkcolor=ink,citecolor=teal,urlcolor=teal,
  bookmarksnumbered=true,bookmarksopen=true,bookmarksopenlevel=1}
\AtBeginDocument{\DeclareFontFamily{U}{msb}{}\DeclareFontShape{U}{msb}{m}{n}{<-> msbm10}{}}
\newcommand{\leanname}[1]{\texttt{\small #1}}
\newcommand{\leanref}[1]{\par\smallskip{\small\raggedright\noindent\textit{Formal proof.} #1\par}}

\hideLIPIcs
\title{Counting All Lattice Rectangles in~\texorpdfstring{$O(N\log N)$}{O(N log N)}~Word~Operations}
\titlerunning{Counting All Lattice Rectangles}
\author{Dmitry Babichev}{Independent researcher, France}{}{}{}
\author{Denis Pinchuk}{Independent researcher, USA}{}{}{}
\authorrunning{Dmitry Babichev and Denis Pinchuk}
\Copyright{Dmitry Babichev and Denis Pinchuk}
\supplement{Lean~4.36 implementation and proofs\\
\href{https://github.com/flykiller/lattice-rectangles-all-values-nlogn}%
{\texttt{github.com/flykiller/lattice-rectangles-all-values-nlogn}}}
\AtBeginDocument{\hypersetup{pdfsubject={Computational geometry and exact counting}}}

\begin{document}
\nolinenumbers
\raggedbottom
\maketitle
\pdfbookmark[1]{Abstract}{abstract}
\begin{abstract}
Let $F(n)$ count the rectangles with vertices in an $n\times n$ grid
of points, including squares and tilted rectangles. We give a deterministic
algorithm that computes the entire table $F(1),\ldots,F(N)$ exactly in
$O(N\log N)$ word operations and $O(N)$ words. This saves a factor
of $\log N$ in both time and space over the word-RAM bounds for the
rational staircase algorithm.
On a logarithmic-cost RAM the same program uses $O(N\log^2 N)$ bit
operations and $O(N\log N)$ bits.

A rectangle whose bounding box has spans $m$ and $m-g$ has
$(n-m)^2+g(n-m)$ placements on every grid with $n>m$.
At each $m$ it therefore suffices to count the shapes and sum
their gaps $g$. We split the two generating functions at a moving cutoff.
A weighted average over cutoff positions preserves every coefficient
we need. For one part, residues at roots of unity yield Fourier sums
over $O(N)$ frequencies. For the other, averaging lets us retain only
$O(N\log N)$ pairs of samples and summation indices. Each pair requires
two interval queries. We answer each in constant time by interpolating
away from the poles and changing the lattice basis near them.

With $O(\log N)$ bits per component, the combined error is at most
$5/16$ in each coefficient, so one rounding step recovers both
integer sequences. A Lean~4.36 proof establishes correctness and
the word and bit bounds for the same execution.
\end{abstract}

\section{Introduction}\label{sec:intro}

Let $F(n)$ count the unordered sets of four points in $\{0,\ldots,n-1\}^2$
that form a nondegenerate rectangle. We include squares and all
orientations. On the $3\times3$ grid there are nine axis-parallel
rectangles and a tenth formed by the four edge midpoints. The input
to our problem is a single integer $N$, and the output is the first
$N$ terms of OEIS sequence A085582~\cite{oeis}. For $N=8$ the table is
\[
  \begin{array}{c|rrrrrrrr}
       n &1&2&3&4&5&6&7&8\\ \hline
    F(n) &0&1&10&44&130&313&640&1192
  \end{array}
\]
Writing the positive entries alone takes $\Omega(N)$ operations.
We show that $O(\log N)$ word operations per entry on average suffice,
including the cost of constructing all auxiliary tables.

\begin{theorem}\label{res:main}
A deterministic algorithm computes the exact table $F(1),\ldots,F(N)$, including
preprocessing and output, in $O(N\log N)$ time and $O(N)$ words on a word RAM with
$\Theta(\log N)$-bit words. On a logarithmic-cost RAM it uses $O(N\log^2 N)$ bit
operations and $O(N\log N)$~bits.
\end{theorem}

\subsection{How the grid sizes share work}

Fix a rectangle up to translation, with bounding-box spans $m$ and
$m-g$. For every $n>m$ it has $(n-m)(n-m+g)$ placements. Thus at
each $m$ we need just two numbers, the count of shapes and the sum
of their gaps $g$. Five running sums then give all $N$ outputs.
For example, the tilted square on the $3\times3$ grid has $m=2$
and $g=0$. Its translates contribute $1,4,9,\ldots$ to
$F(3),F(4),F(5),\ldots$

\subsection{Previous algorithms}

Babichev and Babichev~\cite[Theorem~21 of the full version]{r1}
compute all $N$ entries in $O(N^{3/2})$ arithmetic operations.
Let $\mathcal M(N)$ bound the cost of polynomial multiplication through
degree $N$. Our earlier rational staircase algorithm~\cite[Theorem~2.4]{r2}
uses $O(\mathcal M(N)\log N)$ ring operations.
Its word-RAM analysis assumes a
constant number of fields with $\Theta(\log N)$-bit elements, suitable
roots of unity and a product of characteristics exceeding a certified
bound on $F(N)$. It gives $O(N\log^2 N)$ word operations and $O(N\log N)$
words~\cite[Appendix~B.3, Table~2]{r2}. Theorem~\ref{res:main} saves a
factor of $\log N$ in both bounds and requires no such fields.

For a single prescribed $n$, Babichev and Shpakova give an
$O(n\log n)$ arithmetic algorithm~\cite[Theorem~11.3]{r3} and,
in separate work, a deterministic algorithm using $n^{o(1)}$ bit
operations~\cite{single}.

\subsection{Where the saving comes from}

The two sequences indexed by $m$ are coefficients of generating
functions. The staircase algorithm extracts these coefficients
recursively. We split each series at a variable cutoff and compute
one part by grouping poles and the other by sampling on a circle.
Since every cutoff gives the same total, we can average over cutoff
positions with weights chosen to reduce the cost of sampling.

The sampling step has two obstacles. There are $\Theta(N^{3/2})$
candidate terms, and each can involve a long sum over an interval.
Averaging over cutoffs lets us discard all but $O(N\log N)$
terms within a certified error bound. A data structure of linear size
then answers each interval query in constant time. We add each surviving
term directly to its sample, so we only need room for $O(N)$ samples.

\subsection{The cost model and the formal guarantee}

Put $P=\lceil\log_2(N+2)\rceil$.
The program and two positive integers $a,C$ are fixed before the input.
All words have $w=aP$ bits. Initially one register contains $N$ and the
other seven registers and all memory cells contain zero. The program halts
with $F(i+1)$ in cell $i$ for every $0\le i<N$. If it uses $m$ memory
words, executes $k$ instructions and incurs bit cost $b$, then
\begin{equation}\label{eq:fourcosts}
 \begin{aligned}
 k&\le C(N+1)P,        & m+9&\le C(N+1),\\
 b&\le C(N+1)P^2,      & (m+9)w&\le C(N+1)P .
 \end{aligned}
\end{equation}
The extra nine words hold the registers and the program counter.
These bounds cover preprocessing, output and the halt, even for the
empty output when $N=0$.

The machine supports indexed memory access, branches, shifts,
Boolean operations, addition, subtraction and comparison. Multiplication and division
use programs over these primitives. Both models allow random access.
As in Cook and Reckhow~\cite[Table~I]{cook}, we charge by length in the
logarithmic-cost model. Our bit count includes the memory address,
operands, result
and control. Each instruction costs at most $6w$ bits, so the bit bounds
follow by applying this charge to the same trace.

A Lean~4.36 proof connects the exact count to the instruction trace
and all four bounds for one program (Appendix~\ref{ap:times}).
The bounds are asymptotic. The executable switches from an integer
formula to the fast algorithm at $N=2^{32}$. The compiled word
program has a fixed threshold $L\ge2^{32}$ and produces the same
outputs below it (Section~\ref{sec:assembly}).

\section{Algorithm roadmap}\label{sec:roadmap}

A tilted rectangle has side vectors $x(a,b)$ and $y(-b,a)$.
After accounting for symmetries and treating ties separately, we
have $a>b\ge1$ and $x>y\ge1$. The longer span is $ax+by$ and the
gap is $(a-b)(x-y)$ (Section~\ref{sec:geometry}). Dropping the
coprimality condition on $a,b$ makes the pairs $(a,b)$ and $(x,y)$
interchangeable. A sieve restores coprimality at the end.

\begin{figure}[p]
\centering
\includegraphics[width=.95\linewidth]{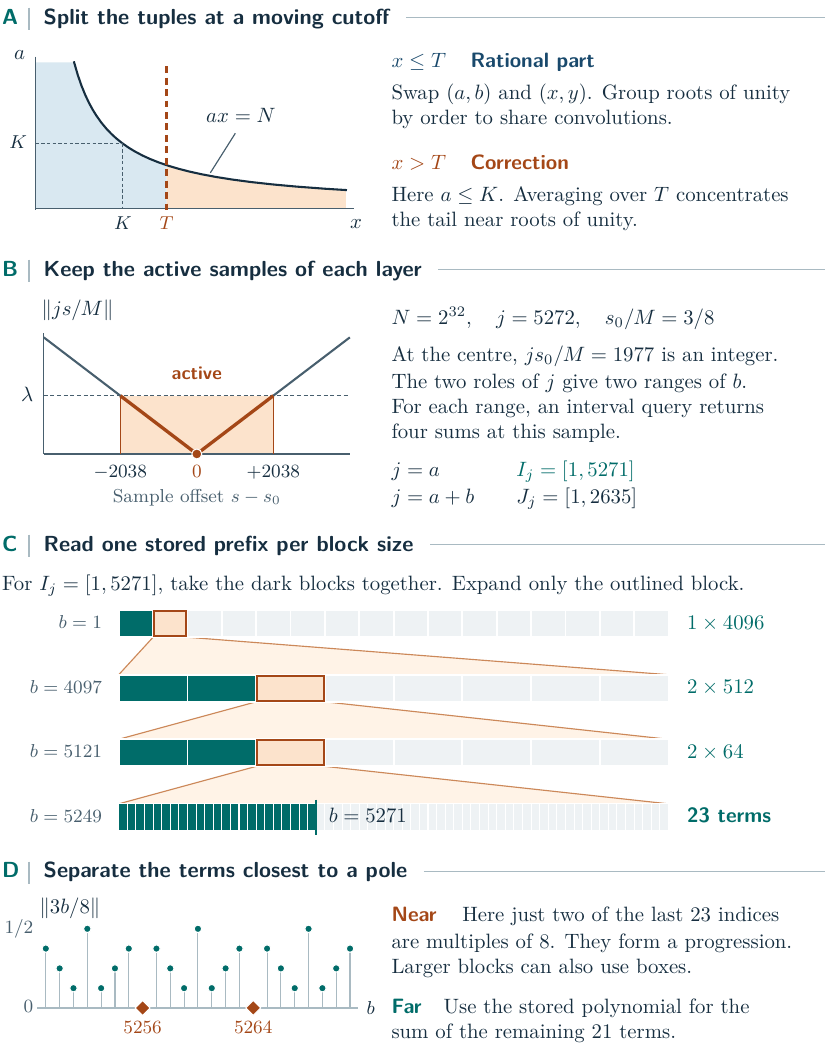}
\caption{From a moving cutoff to an interval query. Panel A shows
the bound $ax\le N$ for a single cutoff. Panels B--D follow the
correction with $N=2^{32}$, $K=65536$, $M=2^{33}$ and $\lambda=82/K$.
Around the sample $s_0=3M/8$, the condition $\|js/M\|\le\lambda$
selects offsets from $-2038$ to $2038$. Each dark group in C uses one
stored prefix. Together they cover $4096+2\cdot512+2\cdot64+23=5271$
indices. Panel D shows the last group at $s_0$.}\label{fig:algorithm}
\end{figure}

\paragraph*{A moving cutoff.}
The span is bilinear, but fixing either pair makes it linear in the
other. Put $K=\lfloor\sqrt N\rfloor$. Since $ax\le N$, either $a\le K$
or $x\le K$. A square-root cover counts the intersection twice and
requires a subtraction~\cite[Lemma~4.2]{r2}. We cut at
$x=T$, with $K\le T<2K$ (Figure~\ref{fig:algorithm}A). For $x\le T$
we fix $x,y$ and sum over $a,b$ to obtain the \emph{rational part}.
For $x>T$ we have $a\le K$, so we fix $a,b$ and sum over $x,y$ to
obtain the \emph{correction}. Each cutoff counts each tuple once.
For $|X|<1$ and a tail $\sum_{x>T}X^x$, moving the cutoff by one
multiplies the sum by $X$. Averaging two consecutive cutoffs thus
multiplies the first tail by $(1+X)/2$, which nearly vanishes for
$X$ close to $-1$. We use $K$ cutoffs to obtain cancellation outside
a narrow arc around $1$.

\paragraph*{Sharing poles across coefficients.}
Short rational generating functions are a standard tool for lattice
points in fixed-dimensional polytopes~\cite{bw}. Finite sums at roots
of unity arise in counting points in rational polygons~\cite{br}.
Here a tuple contributes $z^{ax+by}$. The identity
$ax+by=(a-b)x+b(x+y)$ turns the sums over $a-b$ and $b$ into geometric
series. The poles are roots of unity of order below $4K$, giving
$O(K^2)=O(N)$ distinct frequencies. We collect contributions at each
root and spread them to a common grid. Two Fourier transforms and a
divisor sum recover all coefficients (Section~\ref{sec:rational}).

\begin{table}[t]
\caption{Stages of the large-input algorithm. Work counts operations
on words of $\Theta(P)$ bits, where $P=\lceil\log_2(N+2)\rceil$.
Space includes the temporary storage for each stage.}
\label{tab:stages}
\small
\setlength{\tabcolsep}{3pt}
\begin{tabular*}{\linewidth}{@{\extracolsep{\fill}}lp{0.51\linewidth}rr@{}}
\toprule
Stage & Decomposition and sizes & Work & Space\\
\midrule
\multicolumn{4}{@{}l}{\textit{Geometry} \hspace{3pt} (Section~\ref{sec:geometry})\hspace{1em} Count the tuples and sum their gaps at each span.}\\
\midrule
\multicolumn{4}{@{}l}{\textit{Shared preparation} \hspace{3pt} (Section~\ref{sec:cutoff})}\\[2pt]
Arithmetic & \raggedright Tabulate digit products, quotients and bit lengths (Appendix~\ref{ap:digits}). & $O(N)$ & $O(N)$\\[3pt]
Cutoffs & \raggedright Compute $K$ weights in $O(K^2)$ updates using two layers (Appendices~\ref{ap:decay} and~\ref{ap:weight-arithmetic}). & $O(N)$ & $O(K)$\\
\midrule
\multicolumn{4}{@{}l}{\textit{Rational part} \hspace{3pt} (Section~\ref{sec:rational})}\\[2pt]
Poles & \raggedright Group $O(N)$ roots of unity by order $d<4K$. Convolve within the groups. & $O(NP)$ & $O(N)$\\[3pt]
Coefficients & \raggedright Spread each root to $O(P)$ grid points. Use two Fourier transforms and a divisor sum. & $O(NP)$ & $O(N)$\\
\midrule
\multicolumn{4}{@{}l}{\textit{Correction} \hspace{3pt} (Section~\ref{sec:correction})}\\[2pt]
Window & \raggedright Tabulate the effect of averaging the cutoffs on two grids of $O(P^2N^{1/5})$ and $O(P^2N^{2/5})$ points. & $O(NP)$ & $O(N)$\\[3pt]
Samples & \raggedright Use two interval queries for each of $O(NP)$ active pairs. Recover both arrays by one Fourier transform. & $O(NP)$ & $O(N)$\\
\midrule
\multicolumn{4}{@{}l}{\textit{Interval queries for the correction} \hspace{3pt} (Section~\ref{sec:rotation})}\\[2pt]
Intervals & \raggedright Store prefixes for nested blocks of lengths of order $N^{1/5}$, $N^{3/10}$ and $N^{2/5}$. & $O(NP)$ & $O(N)$\\[3pt]
Near a pole & \raggedright Store $O(P^4N^{13/15})$ records for boxes, $O(N)$ for partial leaves and $O(PN^{7/10})$ for progressions. & $O(NP)$ & $O(N)$\\
\midrule
\textit{Output} & \raggedright Add the parts, round once, restore coprimality and take five prefix sums (Section~\ref{sec:assembly}). & $O(NP)$ & $O(N)$\\
\bottomrule
\end{tabular*}
\end{table}

\paragraph*{Why the correction fits the same budget.}
For the correction we sample on a circle at $M=\Theta(N)$ points.
Summing $z^{ax+by}$ over $1\le y<x$ gives a geometric progression.
Its endpoints give two layers, $j=a$ and $j=a+b$. Testing every
layer at every sample would take $\Theta(MK)=\Theta(N^{3/2})$ operations.
Averaging introduces a Dolph--Chebyshev window. At sample $s$ we keep
only layers with $\|js/M\|\le\lambda$, where $\|\cdot\|$ denotes distance
to the nearest integer and $\lambda=\Theta((\log N)/K)$.
Layer $j$ contributes $2M\lambda+O(j)$ such samples. Thus
$O(MK\lambda+K^2)=O(N\log N)$ pairs survive in total, even though
every layer survives at $s=0$.

\newpage
Each surviving pair gives two intervals of $b$, one for $a=j$ and one
for $a+b=j$ (Figure~\ref{fig:algorithm}\mbox{B--D}). A logarithmic cost
per interval would lose the time saving. We store prefixes at three
block sizes and answer each query in constant time. We interpolate
the terms far from poles. Near a pole, a change of lattice basis packs
the indices into a small box or a single progression. The tables use
$O(N)$ words, and we accumulate contributions directly into $M$ samples.

\paragraph*{Exact recovery.}
One inverse Fourier transform~\cite[Section~12]{tw} recovers the correction.
The two parts can be fractional. We add them before rounding, with
error at most \mbox{$3/32+7/32=5/16<1/2$} per coefficient. Only
then do we apply the sieve and the five running sums (Table~\ref{tab:stages}).

\clearpage
\section{From rectangles to two series}\label{sec:geometry}

A rectangle can fit in many grids. We group shapes by the first
grid in which they fit, so each group needs to be counted only once. We use the
\emph{threshold} $m$ and \emph{bounding-box gap} $g$ of~\cite[Lemma~2.3]{r2}.
To see where they come from, take a primitive direction $(a,b)$ with
$a>b\geq1$. Its perpendicular is $(-b,a)$. Let $x$ and $y$ be the
larger and smaller of the two integer side multipliers. With the larger
one assigned to $(a,b)$, the horizontal span is $ax+by$ and the vertical
span is $ay+bx$. Interchanging the multipliers interchanges the spans.
Reflection preserves both. In either case put
\[
 m=ax+by,\qquad g=m-(ay+bx)=(a-b)(x-y).
\]
Call a tuple \emph{strict} when $a>b\geq1$ and $x>y\geq1$. We count
the cases of equal multipliers and diagonal directions separately.

\begin{center}
\begin{minipage}[c]{0.41\linewidth}
\centering
\includegraphics[width=0.98\linewidth]{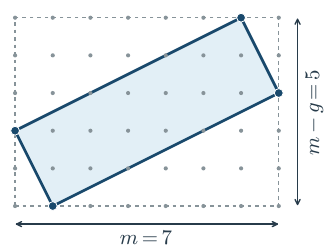}
\end{minipage}\hfill
\begin{minipage}[c]{0.56\linewidth}
For $(a,b,x,y)=(2,1,3,1)$ the long side spans
$3(2,1)$ and the short side spans $(-1,2)$.
The box has width seven and height five, so $g=2$.
On a grid of $n>7$ points per side this shape has
\[
 (n-7)(n-5)=(n-7)^2+2(n-7)
\]
placements. On the $8\times8$ grid there are three.
Each of the four orientations contributes one to the
quadratic coefficient and two to the linear coefficient at $m=7$.
\end{minipage}
\end{center}

We now drop the condition $\gcd(a,b)=1$. This makes $(a,b)$
and $(x,y)$ interchangeable. The two strict kernels are
\[
 H_0(z)=\sum z^m,\quad C_0(z)=\sum gz^m,\quad h_m=[z^m]H_0,\quad c_m=[z^m]C_0.
\]
The sums run over all strict quadruples. A superscript star restricts the corresponding sum to $\gcd(a,b)=1$. This
separation of the geometric count from coprimality follows~\cite[Definition~3.1]{r2}.

\begin{lemma}\label{res:thresholds}
Let $F_0(n)=n(n-1)^2(2n-1)/6$,
$d_m^*=\lfloor(m-1)/2\rfloor$, $X_m=4h_m^*+2d_m^*$ and
$Y_m=4c_m^*$. Then
\begin{equation}\label{eq:translations}
 F(n)=F_0(n)+\underbrace{\sum_{1\leq m<n}((n-m)^2X_m+(n-m)Y_m)}_{F_1(n)}.
\end{equation}
Given $h_m,c_m$ through $N$, the table takes $O(NP)$ further word operations
and $O(N)$ words.
\end{lemma}

\begin{proof}[Proof sketch]
There are two signs of the slope and two assignments of unequal
multipliers, hence the factor four. Equal multipliers leave two signs
and give the $\lfloor(m-1)/2\rfloor$ decompositions $m=u+v$ with
$u>v>0$. Axial and diagonal rectangles contribute $F_0(n)$.
Removing a common divisor $d$ scales both $m$ and $g$ by $d$,
so the raw columns are divisor sums. Invert them by subtracting
prime multiples, then expand $(n-m)^2$ and $n-m$. Only five
prefix sums are needed~\cite[Proposition~8.2]{r2}. Appendix~\ref{ap:geometry} gives the details of the updates.
\end{proof}

\section{Shared preparation and the cutoff}\label{sec:cutoff}

Both parts will use the same integer arithmetic and the same weights
on the cutoffs. The machine starts with zero memory. It first fills
tables of products of short digits, quotients and bit lengths.
A word splits into a constant number of digits, so these tables give
multiplication and division in constant time. Building them takes
$O(N)$ operations and $O(N)$ words (Appendix~\ref{ap:digits}).

Exchanging $(a,b)$ with $(x,y)$ preserves $m=ax+by$ and $g=(a-b)(x-y)$.
We can therefore use the same formula whichever pair is fixed.
Fix $(a,b)$ and put $v=x-y$ and $\ell=a+b$. Then
$m=av+\ell y$ and $g=(a-b)v$. The new indices $v,y$ run independently
over the positive integers.

The two sums we need for a ratio $u$ with $|u|<1$ are
\[
  A(u)=\sum_{y\ge1}u^y=\frac{u}{1-u},\qquad
  B(u)=\sum_{y\ge1}y u^y=uA'(u)=\frac{u}{(1-u)^2}.
\]
A subscript specifies the argument, $V_j(z)=V(z^j)$. We omit $z$
when it is fixed. For example $A_a=A(z^a)$.
The sum over $y$ gives $A_\ell$. The sum over $v$ gives $A_a$ for
the count and $B_a$ for the weight $v$. Summing also over $1\le b<a$
gives the layers of~\cite[Lemma~3.2]{r2},
\[
 \mathcal H_a=A_a\sum_{a<\ell<2a}A_\ell,\qquad
 \mathcal C_a=B_a\sum_{a<\ell<2a}(2a-\ell)A_\ell .
\]
Summing the layers gives $H_0,C_0$.

For $K=\lfloor\sqrt N\rfloor$ the symmetry in~\cite[Lemma~4.2]{r2} gives
$H_0=2H_{\mathrm s}-H_\cap$ through degree $N$, where $H_{\mathrm s}$
restricts $a\leq K$ and $H_\cap$ restricts both $a,x\leq K$.
The same identity holds for $C_0$. We use the symmetry on one side
of a cut at $x=T$, where $K\le T<2K$. Exchanging the pairs on
$x\le T$ gives the complete layers $a\le T$. On $x>T$ we retain
the original pairs and sum the tail for each $a\le K$.

Give cutoff $T=K+h$ weight $w_h\ge0$, with $\sum_{h=0}^{K-1}w_h=1$.
A quadruple belongs to the first sum for every $T\ge x$ and to the
tail for every $T<x$. Its two weights therefore add to one.
For example, equal weights on $K$ and $K+1$ put half of each
quadruple with $x=K+1$ in each sum. In general we encode all cutoff
weights in a single polynomial $W(X)=\sum_{h=0}^{K-1}w_hX^h$ and write
\[
 \phi(x)=\sum_{h:\,K+h\ge x}w_h .
\]
Thus $\phi(x)$ is the weight of the complete layers and $1-\phi(x)$
the weight of the tail for a given $x$. For a fixed cutoff,
$\sum_{x>T}X^x=X^TA(X)$. Averaging gives
\begin{equation}\label{eq:tail}
 D(X)=\sum_{x\ge1}(1-\phi(x))X^x=X^KA(X)W(X).
\end{equation}
Taking $X=z^j$ shows the benefit of moving the cut. In the two-cut
example the factor $X^K$ becomes $X^K(1+X)/2$. The terms nearly cancel
near $X=-1$ and reinforce each other near $X=1$. The weights in
Section~\ref{sec:correction} extend this cancellation to the region
outside a narrow arc about $1$. One evaluation of $W$ combines all cutoffs.
To form the weights we update two successive arrays of polynomial
coefficients. The recurrence uses $O(K^2)=O(N)$ operations and
$O(K)$ words. The rational part uses the cumulative weights $\phi$,
and the correction uses $W$ (Appendices~\ref{ap:decay} and~\ref{ap:weight-arithmetic}).

To insert a factor $x$ while preserving the exponent, use the operator
$\dot V(X)=XV'(X)$. Thus $\dot A=B$, $\dot W(X)=XW'(X)$ and
\[
 D_j=D(z^j),\qquad
 \dot D_j=\dot D(z^j)=\sum_{x\ge1}x(1-\phi(x))z^{jx}.
\]
We apply the dot before substituting $X=z^j$.

\begin{lemma}\label{res:decomposition}
Write $S_H,S_C$ for the count and gap sum from the complete layers
and $E_H,E_C$ for the corresponding tails. Through degree $N$ we have
$H_0=S_H+E_H$ and $C_0=S_C+E_C$. In each summand put $\ell=a+b$.
\begin{equation}\label{eq:rational}
  S_H=\sum_{1\leq b<a<2K}\phi(a) A_a A_\ell,\qquad S_C=\sum_{1\leq b<a<2K}\phi(a)(a-b) B_a A_\ell,
\end{equation}
\begin{equation}\label{eq:unweighted}
  E_H=\sum_{1\leq b<a\leq K}(A_b D_a-(1+A_b)D_\ell),
\end{equation}
\begin{equation}\label{eq:weighted}
  E_C=\sum_{1\leq b<a\leq K}(a-b)\bigl(A_b\dot D_a-B_b\cdot(D_a-D_\ell)\bigr).
\end{equation}
Each of the four series has nonnegative coefficients of size $O(n^2\log^3(2n))$ in degree $n\geq1$.
\end{lemma}

\begin{proof}[Proof sketch]
For $x\le T$, exchange the two pairs and sum the complete layers.
For $x>T$ only $a\le K$ can matter through degree $N$.
For $u=z^b$, subtract the tail starting at $y=x$ to get
\[
  \sum_{y=1}^{x-1}z^{ax+by}=z^{ax}A(z^b)-z^{(a+b)x}(1+A(z^b)).
\]
Summing the two endpoints over $x>T$ and averaging over the cutoffs
gives $D_a,D_\ell$. Differentiating with respect to the
first geometric variable inserts $x-y$.
The bound follows by counting factorizations of the two summands
in $n=ax+by$. Details are in Appendix~\ref{ap:split}.
\end{proof}

\section{The rational part}\label{sec:rational}

Each factor $1-z^j$ in a denominator vanishes at the $j$th roots of
unity. A pole at a root $\rho$ contributes an oscillation $\rho^{-n}$
to the coefficient of degree $n$. For example, the two poles of
$1/(1-z^2)$ at $1$ and $-1$ give the coefficient $(1+(-1)^n)/2$.
A pole of multiplicity two or three also introduces a linear or
quadratic factor in $n$. Many summands of~\eqref{eq:rational} share a
pole. We collect their contributions at that root once for all $n$.

Since $a<a+b<2a<4K$, all roots have order below $4K$.
We group them by the least $d>0$ with $\rho^d=1$, as in Sylvester's
waves for restricted partitions~\cite[Eq.~(1.4)]{waves}. We store the two
real coefficient sequences in one complex array.

\begin{theorem}\label{res:poles}
The coefficients of $S_H+\mathrm i S_C$ in degrees $1,\ldots,N$
can be computed to absolute error at most $3/32$ in $O(NP)$
word operations and $O(N)$ words on the large-input branch.
\end{theorem}

\begin{proof}
Write $\mathrm{e}(t)=\exp(2\pi\mathrm i t)$ and let $U$ denote either rational
function. At a root $\rho=\mathrm{e}(u/d)$ of exact order $d$, define the
three coefficients $p_1(\rho),p_2(\rho),p_3(\rho)$ by
\[
  U(\rho\exp(-v))=\sum_{\nu=1}^3 p_\nu(\rho)v^{-\nu}+O(1).
\]
Since $U$ is bounded at infinity, $U(z)z^{-n-1}$ has zero residue there for $n\geq1$.
In the local variable $v$, $dz/z=-dv$. The residue theorem therefore gives
\begin{equation}\label{eq:residues}
  [z^n]U=\sum_\rho \rho^{-n}\left(p_1(\rho)+n p_2(\rho)+\frac{n^2}{2}p_3(\rho)\right).
\end{equation}

First collect the weights for each denominator $d$. A factor with
index $k$ is singular exactly when $d\mid k$, independently of $u$.
A regular partner with index $k'$ depends on $u$ only through
$uk'\bmod d$. Appendix~\ref{ap:roots} gives the local expansions and
reduces the remaining sums to convolutions on groups of units.

Next sum the phases in~\eqref{eq:residues} for all outputs at once.
Use a nonuniform Fourier sum~\cite{r6} with frequencies $u/d$. Centre the output indices at
$\lceil N/2\rceil$ to shorten the interpolation range. Spread each
shifted weight to $2t=O(P)$ consecutive points of an oversampled grid
as in~\eqref{eq:pole-grid}. The interpolation weights are the same for
all outputs. Two Fourier transforms give the sums for $p_1$ and $p_2$.
For $p_3$ a pair of indices $a,j$ contributes the same weight at every
common root. Their phases sum to zero unless $\gcd(a,j)$ divides the
output index, so a divisor sum gives the third term.

There are $O(K^2)$ roots. The convolutions, spreading and divisor sum
take $O(NP)$ time in $O(N)$ words. Appendix~\ref{ap:grid} bounds the
interpolation error by $1/32$ and the error of the two transforms and
remaining arithmetic by $1/16$, giving $3/32$ in total.
\end{proof}

\section{Recovering the correction from samples}\label{sec:correction}

We still need the contribution from $x>T$ to the count and the gap
sum at every span. Our goal is to recover both arrays with one
inverse Fourier transform. We take $M>N$ samples, with $M$ a power
of two of order $N$. With a total budget of $O(N\log N)$ operations,
we can spend $O(\log N)$ operations per sample on average. Averaging
the cutoff will let us meet this budget.

As $z$ travels once around the circle, the monomial $z^m$ makes
$m$ turns. Sampling at $M$ equally spaced points and applying an
inverse Fourier transform separates the coefficients by $m\bmod M$.
Powers $z^n$ and $z^{n+M}$ have the same phase at every sample,
but their magnitudes differ by a factor $r^M$ on a circle of radius
$r<1$. This damps the contribution from higher degrees. Recovering
the coefficient at $n$ requires division by $r^n$, so we choose
$r$ close enough to one to control the amplification $r^{-N}$.
See Bornemann~\cite[Sections~2--3]{bornemann} for the role of the radius.

For instance, take $E(z)=c z^n+d z^{n+M}$ with $1\le n\le N<M$.
At the sample $z_s=r\exp(2\pi\mathrm i s/M)$ we have
$z_s^{n+M}=r^M z_s^n$. After the transform and division by $r^n$,
the entry for $n$ is $c+d r^M$. In the full series each further
step of $M$ in the degree costs another factor $r^M$. This is how
we control the contribution of the infinite tail to all $N$ answers.

\subsection{Which layers matter at a sample?}\label{sec:active}

In~\eqref{eq:unweighted} and~\eqref{eq:weighted}, collect the terms
containing $D_j$ or $\dot D_j$ into layer $j$. For instance,
$(a,b)=(5,3)$ contributes $A_3 D_5$ to layer $5$ and
$-(1+A_3)D_8$ to layer $8$ in the count. At a fixed sample $s$,
all the terms in layer $j$ share the same argument $X=z_s^j$ of
the cutoff polynomial $W$. We can therefore decide whether to
evaluate the whole layer before summing over $b$.

When $js/M$ is an integer, all the powers $1,X,\ldots,X^{K-1}$
point in the same direction. Moving away from an integer spreads out
their phases. We choose the weights so that cancellation makes both
$D_j$ and $\dot D_j$ small outside a narrow arc. With $\|\cdot\|$
denoting distance to the nearest integer, the test for an
\emph{active pair} $(s,j)$ is
\[
  \|js/M\|\le\lambda,\qquad
  \lambda=\Theta\bigl((\log N)/K\bigr).
\]

For a fixed $j$, the active samples lie around the fractions $k/j$
on the circle (Figure~\ref{fig:algorithm}B). There are $j$ arcs of
length $2\lambda/j$, so together they occupy a fraction $2\lambda$
of the circle. Over fewer than $2K$ layers this gives $O(\log N)$
active layers per sample on average, including the cost of rounding
the endpoints. We can list the samples in each arc directly. At
$s=0$ every layer is active, which is why we count pairs over the
whole circle.

\subsection{What one active pair requires}

Fix an active pair $(s,j)$ and set $z=z_s$. The pairs $(a,b)$
contributing to layer $j$ lie on the row $a=j$ or the diagonal
$a+b=j$. Intersecting each with $1\le b<a\le K$ gives two intervals
of $b$, respectively,
\[
 I_j=\begin{cases}[1,j-1]&j\le K,\\ \varnothing&j>K,\end{cases}
 \qquad J_j=[\max(1,j-K),\lfloor(j-1)/2\rfloor].
\]
\begin{example}[Layer $j=8$ at sample $s=0$]\label{ex:layer}
Take $K\ge8$. The pair $(5,3)$ from Section~\ref{sec:active}
lies on the diagonal $a+b=8$. Here $I_8=[1,7]$ and $J_8=[1,3]$.
The row $(8,1),\ldots,(8,7)$ adds $A_1+\cdots+A_7$ to the multiplier
of $D_8$ in the count. The diagonal $(7,1),(6,2),(5,3)$ subtracts
$3+A_1+A_2+A_3$. The first three fractions cancel, leaving
\[
  D_8\bigl(A_4+A_5+A_6+A_7-3\bigr).
\]
\end{example}

For a general active pair $(s,j)$, the gap sum also needs the factor
$a-b$. It equals $j-b$ on the row and $j-2b$ on the diagonal. Both
are linear in $b$, so for each interval $I$ we ask for four numbers,
\[
   \mathcal S_{V,p}(I)=\sum_{b\in I}(b/K)^p V(z_s^b),
   \qquad V\in\{A,B\},\quad p\in\{0,1\}.
\]
Empty intervals give zero. Combine both replies with $D_j,\dot D_j$
(Appendix~\ref{ap:cost}) and add the count plus $\mathrm i$ times the gap sum
to sample $s$. Both can be complex, but their coefficients are real,
so inversion separates the two sequences.

\begin{theorem}\label{res:window}
For $N\ge2^{32}$ we can recover $[z^n](E_H+\mathrm i E_C)$ for all
$1\le n\le N$ to absolute error at most $7/32$ in $O(NP)$ word
operations and $O(N)$ words, using two queries per active pair
and one inverse Fourier transform.
\end{theorem}

\begin{proof}[Proof sketch]
Wider arcs improve accuracy. The mean number of active layers
grows linearly in $K\lambda$, while the Dolph--Chebyshev
window~\cite{dolph} decays exponentially in $K\lambda$ outside the arcs.
Taking $K\lambda$ of order $\log N$ offsets the polynomial growth
of the kernel sums and $r^{-N}$ (Appendix~\ref{ap:samp}).

After $O(NP)$ work in $O(N)$ words we obtain $W(X),\dot W(X)$
(Lemma~\ref{res:precision}) and both replies (Section~\ref{sec:rotation})
in constant time per pair. We add the $O(NP)$ contributions directly
to the $M$ samples. The sampling,
truncation and arithmetic errors sum to at most $7/32$
(Lemma~\ref{res:roundoff} and Section~\ref{sec:assembly}).
\end{proof}
\section{Interval sums along a rotation}\label{sec:rotation}

Fix $\theta=s/M$. Proximity of $j\theta$ to an integer selects layers
(Section~\ref{sec:correction}). Within each layer we need every $b$ in
its two intervals. Both kernels have a pole at $1$. When $b\theta$
is near an integer, $1-z_s^b$ can be small and the summand can vary sharply.

We share data across samples in each angular cell. For each block we
tabulate the terms that can approach a pole in the cell and interpolate
the sum of the others. Two prefixes give an interval. Odlyzko and
Sch\"onhage~\cite[Section~4]{os} use a related grouping by distance to
poles to evaluate rational functions at roots of unity.

\begin{theorem}\label{res:tree}
After $O(NP)$ preprocessing in $O(N)$ words, every interval in $[1,K]$ at every sample
admits the four sums $\mathcal S_{V,p}$ with the errors of Lemma~\ref{res:precision} in $O(1)$
word operations. The bound is worst case and does not depend on the order of the
queries.
\end{theorem}

\subsection{An index tree and nested angular grids}

Successive block lengths differ by a factor of order $R$. We choose
$R$ by counting the entries in the smallest blocks. At length
$d$ there are at most $K/d$ complete blocks.
Linear space allows us to divide the circle into $\Theta(Kd)$ cells,
since $K^2\le N$. Within a cell the phase $b\theta$ changes by
$O(1/d)$ for every $b\le K$. To interpolate with fixed degree we
keep the distance from an integer larger than this change by a factor
of order $R$. This leaves a strip of width $O(R/d)$ for separate
treatment. Taking the smallest blocks, or \emph{leaves}, of length
$\Theta(R^2)$ keeps even the widest strip within $O(1/R)$ of a pole.

A query can end anywhere inside a leaf. We tabulate every prefix
length, rounding its starting phase and its increment per index.
We reserve the points whose rounded phases are within a small multiple
of $1/d$ of an integer for a single progression (Appendix~\ref{sec:lookup}). For the others
we want a rounding error of order $1/(dR)$. An error in the increment
accumulates over $d$ steps, so we use meshes of orders $1/(dR)$ and
$1/(d^2R)$, respectively. With $d$ endpoints this gives
$O((dR)(d^2R)d)=O(d^4R^2)=O(R^{10})$ records.

Balancing $R^{10}$ with $N$ gives $R=\Theta(N^{1/10})$, hence
$K=\Theta(R^5)$. Grouping $\Theta(R)$ children at a time takes us
from $R^2$ to $R^5$ in three steps, via $R^3$ and $R^4$.

For exact divisibility put $q=\lceil\log_2 K\rceil$,
$R=2^{\lceil P/10\rceil}$ and take the three block lengths
\[
  d_i=2^{\lfloor iq/5\rfloor},\qquad i=2,3,4.
\]
At each level a group consists of the children of one larger block,
with a single group at the top. We stop at $K$. Within each group we
store the sums over the first child, the first two children, and so on.
A query uses only one such prefix per level.

A block of length $d$ uses the scale $m=\max(512R^2,d)$.
Divide $[0,1)$ into $16Km$ equal half-open cells and write $t$ for
the midpoint of the cell containing the sample angle $s/M$.
The grids are nested. One entry per full block and cell gives
\[
 \left\lfloor K/d\right\rfloor\,16Km=O(N)
\]
entries, since $m/d$ is bounded. In particular $512R^2\le8192d_2$.
The width of a cell ensures that $b$ times the angle changes by at
most $1/(32m)$ from its midpoint for every $b\le K$.

\subsection{How to represent the near terms}

For a group starting just after $b_0$, let $\ell$ be the nearest
integer to $bt$. The indices near a pole give integer pairs $(b,\ell)$
in the strip
\[
  b_0<b\le b_0+\text{group length},\qquad
  |bt-\ell|< H_m,\qquad H_m=R/(2m).
\]
A group contains $O(R)$ blocks, so its length is $O(Rd)$.
Multiplying this length by the strip width $2H_m=O(R/d)$ gives
area $O(R^2)$. This is the reason for the factor $R$ between
successive block lengths. The lattice points can concentrate on a
line even in a strip of small area. We store such a line as an
arithmetic progression. In the two-dimensional case we change
coordinates so that a rectangular array of integer pairs, called a
\emph{box}, covers all required points. Moving by one row or column
adds a fixed integer vector to $(b,\ell)$.

\begin{lemma}\label{res:basis}
For each cell and group, a near set can be constructed in $O(P)$
operations. It contains the strip and is contained in
$|bt-\ell|\le36H_m$. It is either a single arithmetic progression
(possibly empty) or the restriction to the group of an integer box
with at most $192R^2$ points. On the box, $b$ and $\ell$ are affine
functions of the coordinates.
\end{lemma}

A reduced basis gives the box. If one coordinate is fixed, clipping
the other leaves a progression. Otherwise both coordinate ranges can
be rounded up to dyadic widths with bounded loss.
Appendix~\ref{ap:box} proves the assertion. The same box serves all
prefixes of a group. Ordering it by $b$ turns the union of preceding
children into a prefix, whose rank can be prepared in advance.
Arbitrary query endpoints are needed only inside a leaf.
Babichev and Shpakova~\cite[Section~7]{r3} share grids across endpoint
queries with a common Euclidean path. Here a cell groups angles and a box
stores indices near a pole.

\begin{lemma}\label{res:near}
The near part of a stored sibling prefix and an arbitrary partial
leaf can be evaluated in $O(1)$ operations per query. All shared
tables and boundary data for the three levels can be prepared in
$O(NP)$ operations and $O(N)$ words. The construction supplies
both the interpolation data and the query values with the
precisions of Appendices~\ref{ap:far} and~\ref{sec:lookup}.
\end{lemma}

\begin{proof}[Proof sketch]
Round the coefficients of the affine phase on the box. On most points
one can then expand about the rounded phase and store prefix sums of
the expansion coefficients. For points whose distance to a pole is comparable to the rounding error,
a determinant bound puts all of them on one line. They can be summed by the same progression algorithm
as a long row. Appendix~\ref{sec:lookup} gives the construction, including
the count of table addresses and the errors at each type of entry.
\end{proof}

\subsection{Building and querying the tree}

\begin{proof}[Proof of Theorem~\ref{res:tree}]
For every sibling prefix and cell we store at most three polynomials
representing its far terms. The distance $H_m$ exceeds the possible
phase change across a half-cell by a factor at least $16R$. This is
why a fixed degree suffices. We interpolate on $\prnodes$ fixed
rational nodes in each cell. At a leaf the new data are the sums
over the whole leaf minus its part of the near set.

Suppose a larger block can reuse the preceding level. Write $C$ for
the child group's near set, and $B'$ for the new near set clipped to
this block. The test for reuse ensures $B'\subseteq C$. If $F_b(u)$
is the summand at angle $u$ and $\mathcal I$ denotes interpolation on
the finer cell, append to the inherited polynomials
\[
   \mathcal I\left(\sum_{b\in C} F_b-\sum_{b\in B'} F_b\right).
\]
The difference inserts exactly the newly far terms. Each inherited polynomial keeps its original angular coordinate
and its original interpolation error. If the two scales are too close
for reuse, form the whole block from a bounded number of leaf sums.
Add the result to the preceding sibling prefix, starting afresh at
each group boundary.

For a prefix ending at $e>0$, put $b_i=d_i\lfloor(e-1)/d_i\rfloor$.
Thus a prefix ending exactly at a leaf boundary still uses that leaf.
The complete pieces and the partial leaf are
\[
   (0,b_4],\quad(b_4,b_3],\quad(b_3,b_2],\quad(b_2,e].
\]
In Figure~\ref{fig:algorithm}, $e=5271$ and
$(b_4,b_3,b_2)=(4096,5120,5248)$. Each middle piece uses one
stored sum for two children. For each complete piece use its polynomials
and near sum. The leaf table gives the last $23$ terms. At $s_0/M=3/8$
it handles the multiples of eight, $5256$ and $5264$, separately from
the other $21$.

The empty prefix has sum zero. Subtract two prefixes for an interval.
Integer division locates all pieces and cells independently of prior queries.

Appendix~\ref{ap:far} bounds the error of this partition by
\eqref{eq:interval-tolerance} and the number of interpolation jobs
by $O(N)$. Lemma~\ref{res:near} and the $O(P)$ operations per
boundary give the stated preparation bounds. The arithmetic and
memory conventions are detailed in Appendix~\ref{sec:arithmetic}.
\end{proof}

\section{Assembling the algorithm}\label{sec:assembly}

For $n>m$, spans $m$ and $m-g$ give $(n-m)(n-m+g)$ placements.
We convert strict quadruples into oriented shapes by
Lemma~\ref{res:thresholds}. At each $m$ we need the number of these
shapes and the sum of their gaps.

To illustrate the identity of Section~\ref{sec:cutoff}, take $N=11$
and give $T=3,4$ equal weights. The strict quadruples with $m=10$ are
\[
 (a,b,x,y)=(2,1,4,2),\quad (3,1,3,1),\quad (4,2,2,1).
\]
Their gaps are $2,4,2$. The first tuple has $x=4$, so it goes to the
correction for $T=3$ and to the rational part for $T=4$. Each part
gets half a count and half its gap. The other two tuples always go
to the rational part. Here $[z^m]$ selects the coefficient at span $m$.

\begin{center}
\begin{tabular*}{\linewidth}{@{\extracolsep{\fill}}lccrr@{}}
\toprule
&\multicolumn{2}{c}{Any span $m$}&\multicolumn{2}{c}{Example $m=10$}\\
\cmidrule(lr){2-3}\cmidrule(l){4-5}
Contribution & Count & Sum of gaps & Count & Sum of gaps\\
\midrule
Rational part & $[z^m]S_H$ & $[z^m]S_C$ & $5/2$ & $7$\\
Correction & $[z^m]E_H$ & $[z^m]E_C$ & $1/2$ & $1$\\
\midrule
All strict quadruples & $h_m$ & $c_m$ & $3$ & $8$\\
Primitive directions only & $h_m^*$ & $c_m^*$ & $2$ & $6$\\
\midrule
Unequal multipliers, all orientations & $4h_m^*$ & $4c_m^*$ & $8$ & $24$\\
Equal multipliers, both slopes & $2\lfloor(m-1)/2\rfloor$ & $0$ & $8$ & $0$\\
\midrule
Total for $F_1$ at span $m$ & $X_m$ & $Y_m$ & $16$ & $24$\\
\bottomrule
\end{tabular*}
\end{center}

Add the first two rows column by column and round each sum once.
The sieve removes $(4,2,2,1)$ because its direction $(4,2)$ has a
common factor of two. It describes the same sides as $(2,1,4,2)$.
Each remaining tuple gives four orientations. Equal multipliers give
four splits $10=9+1=8+2=7+3=6+4$, each with two slopes and zero gap.

At $n=11$ the two strict shapes have $3$ and $5$ placements per
orientation. The eight equal-multiplier shapes have one each.
Thus $4(3+5)+8=40$, exactly $(11-10)^2\cdot16+(11-10)\cdot24$ from
the last row. Smaller spans contribute $1188$ to $F_1(11)$. Adding
the axial and diagonal rectangles gives $F(11)=3850+1188+40=5078$.

Summing the placement formula over $1\le m<n$ gives
\[
  F_1(n)=n^2\sum X_m-2n\sum mX_m+\sum m^2X_m+n\sum Y_m-\sum mY_m .
\]
Only $m=n$ enters the five sums at the next step. Updating them and
adding $F_0(n+1)$ takes constant time per output.

\subsection{How accurate must the computation be?}
By Lemma~\ref{res:decomposition} the target is the Gaussian integer
$h_n+\mathrm i c_n$. As in Fourier multiplication~\cite[Section~4]{hvl},
error below half a unit suffices. We measure all six errors after scaling.
The first two rows account for the rational part (Theorem~\ref{res:poles}).

\begin{center}
\begin{tabular}{@{}lrc@{}}
\toprule
Source of error & Bound & Derivation\\
\midrule
Spreading the poles & $1/32$ & \eqref{eq:pole-margin}\\
Arithmetic in the rational part & $1/16$ & Appendix~\ref{ap:grid}\\
Higher degrees in the sampled correction & $1/32$ & Appendix~\ref{ap:samp}\\
Omitting inactive pairs & $1/16$ & \eqref{eq:omitted}--\eqref{eq:places}\\
Computing samples and transforming them & $1/16$ & Lemma~\ref{res:roundoff}\\
Approximating the final scale $1/(Mr^n)$ & $1/16$ & Lemma~\ref{res:roundoff}\\
\bottomrule
\end{tabular}
\end{center}
Let $Z_n$ be the sum of the rational part computed in
Section~\ref{sec:rational} and the scaled inverse transform of the
correction in Section~\ref{sec:correction}, both at degree $n$. Then
\begin{equation}\label{eq:budget}
 \bigl|Z_n-(h_n+\mathrm i c_n)\bigr|
 \le 2\cdot\frac1{32}+4\cdot\frac1{16}
 =\frac5{16}<\frac12 .
\end{equation}
The precision in~\eqref{eq:places} accounts for the amplification of
sample errors by up to $r^{-N}$.

\subsection{One program for all inputs}
\begin{proof}[Proof of Theorem~\ref{res:main}]
Rounding both components in~\eqref{eq:budget} recovers every $h_n,c_n$.
The sieve and Lemma~\ref{res:thresholds} then give the full table.
By Theorems~\ref{res:poles} and~\ref{res:window} both parts together
take $O(NP)$ word operations in $O(N)$ words. This also covers
the arithmetic tables (Appendix~\ref{sec:arithmetic}), the sieve
and the five running sums (Appendix~\ref{ap:geometry}).

The executable uses the integer formula of Section~\ref{sec:geometry}
below $2^{32}$ and the fast algorithm thereafter. The word program
uses a fixed threshold $L\ge2^{32}$ that also ensures the space and
instruction bounds (Appendix~\ref{ap:machine}). For $N<L$ it writes
the first $N$ entries of a fixed table compiled from the integer
formula. For $N\ge L$ it runs the fast algorithm. The two programs
thus agree even for $2^{32}\le N<L$. The sole input is $N$, with
empty output when $N=0$.

Each instruction costs at most $6w$ for $w=aP$. Multiplying the
instruction bound by $6w$ and the space bound by $w$ gives the bit
bounds in~\eqref{eq:fourcosts} for the same execution, increasing
the common constant $C$ if needed.
\end{proof}

\leanref{In Lean~4~\cite{lean}, the error bound is \leanname{ZTransform.finalError} in
\leanname{IntegerError.lean}. The theorems
\leanname{TableProgram.certified} and \leanname{Rectangles.Paper.provedMain}
give the connection with the executable array and the four bounds.}

\clearpage
\pdfbookmark[2]{Future work}{future}
\subsection*{Future work}

Since $F(n)>0$ for $n\ge2$, producing the table requires $\Omega(N)$
memory writes. Our $O(N\log N)$ time bound is already within a
logarithmic factor of this lower bound.

Raising $K$ above $\sqrt N$ in the cutoff range $K\le T<2K$ moves more
tuples to the rational part, with $O(K^2)$ possible poles. For $x>T$,
the bound $ax\le N$ leaves $O(N/K)$ layers in the correction. Averaging
over $K$ cutoffs keeps $O(NP/K)$ samples active per layer
(Section~\ref{sec:active}). Balancing $K^2$ against $N^2P/K^2$ gives
$K\asymp\sqrt N\,P^{1/4}$ and $O(N\sqrt P)$ poles and active pairs.
Nearby poles could share the grid updates of Section~\ref{sec:rational}.

To share short Fourier transforms~\cite{fourierexp}, label a batch of
$P^{O(1)}$ inputs with $O(\log P)$ bits per input. Group pairs by the
positions of matching blocks. With $\Theta(\sqrt{\log P})$ bits per block,
the numbers of block values and agreement patterns are both
$\exp(O(\sqrt{\log P}))$. A polynomial overhead in these counts would
lead to a target for the entire table of
\[
  N\sqrt{\log N}\,\exp\!\bigl(O(\sqrt{\log\log N})\bigr)
  \quad\text{word operations using } O(N)\text{ words of memory}.
\]
The challenge is to meet this budget across all recursive levels
while guaranteeing correct rounding with $O(P)$-bit arithmetic.

\pdfbookmark[1]{Guide to the appendices}{guide}
\subsection*{Guide to the appendices}

\begin{center}
\small
\begin{tabular*}{\linewidth}{@{\extracolsep{\fill}}llr@{}}
\toprule
Appendix & Calculation or proof & Page\\
\midrule
\ref{ap:geometry} & From the two coefficient arrays to the exact counts & \pageref{ap:geometry}\\
\ref{ap:split} & The weighted partition at $x=T$ & \pageref{ap:split}\\
\ref{ap:samp} & Sampling radius, active pairs and decay of the window & \pageref{ap:samp}\\
\ref{ap:cost} & The two window meshes and the error per interval & \pageref{ap:cost}\\
\ref{ap:box} & Lattice bases and the three levels of the interval tree & \pageref{ap:box}\\
\ref{ap:far} & Interpolation and the choice of degree & \pageref{ap:far}\\
\ref{sec:lookup} & Boxes, partial leaves and arithmetic progressions & \pageref{sec:lookup}\\
\ref{ap:roots} & Laurent coefficients and group convolutions & \pageref{ap:roots}\\
\ref{ap:grid} & From roots of unity to two Fourier transforms & \pageref{ap:grid}\\
\ref{sec:arithmetic} & Integer arithmetic, transforms and precision & \pageref{sec:arithmetic}\\
\ref{ap:machine} & One word program and the four resource bounds & \pageref{ap:machine}\\
\ref{ap:times} & The Lean proof and independent rectangle counts & \pageref{ap:times}\\
\ref{ap:example} & Size of the constants at $N=2^{32}$ & \pageref{ap:example}\\
\bottomrule
\end{tabular*}
\end{center}
\medskip
\pdfbookmark[1]{AI methodology}{ai}
\section*{AI methodology}

We used OpenAI's ChatGPT and Codex to explore algorithmic ideas, develop
proofs, search the literature, and draft and revise the manuscript.
For this revision, Codex helped reorganise the exposition, update the
references and shorten the appendices.
The tools generated and revised Lean code, including the executable
algorithm and its proofs, and helped design and run tests. Lean~4.36
checked the formal proof. We also compared the executable program with
independent counts based on rectangle diagonals.

\pdfbookmark[1]{References}{refs}

\clearpage
\appendix
\section{Geometry and the weighted partition}\label{ap:geometry}
\subsection{Primitive directions and translations}

\begin{proof}[Proof of Lemma~\ref{res:thresholds}]
The parametrisation in~\cite[Lemma~2.3]{r2} gives $F_0$ for the
axial and diagonal directions and multiplicities four and two for
unequal and equal multipliers. In the equal case $(ax,bx)$ ranges
bijectively over $u>v>0$ with $u+v=m$, since $x=\gcd(u,v)$.
Grouping by $m$ gives~\eqref{eq:translations}. The five prefix sums
in Section~\ref{sec:assembly} implement~\cite[Proposition~8.2]{r2}
in linear time and space. We detail how the word program recovers
the primitive columns.

Removing $d=\gcd(a,b)$ divides both $m$ and $g$ by $d$, so
\[
 h_m=\sum_{d\mid m}h^*_{m/d},\qquad
 c_m=\sum_{d\mid m}d\,c^*_{m/d}.
\]
For each prime $p\le N$ and $k=\lfloor N/p\rfloor,\ldots,1$, subtract
$h_k$ from $h_{pk}$ and $p c_k$ from $c_{pk}$. This is prime-by-prime
M\"obius inversion~\cite[Algorithm~4]{kaski}. Descending $k$ reads the
old sources. The map $d\mapsto pd$ then cancels exactly the remaining
divisors divisible by $p$, preserving nonnegativity in both columns.

To enumerate $dk\le N$ in lexicographic order, take $B=2^v$ for
$v=0,\ldots,P$, $w_v=\lfloor N/B\rfloor$, and $0\le z<N$. Skip empty
levels $w_v=0$. Otherwise use
\begin{equation}\label{eq:harmonic}
 d=B+\lfloor z/w_v\rfloor,\qquad k=1+(z\bmod w_v).
\end{equation}
Keep $d<2B$ and $dk\le N$. Each pair occurs once at
$v=\lfloor\log_2 d\rfloor$ and $z=(d-B)w_v+k-1<Bw_v\le N$.
Mark composites $dk$ with $d,k>1$ in a forward pass. Two reverse
passes over the same slots implement the two inversions on prime rows.
These passes use $O(NP)$ operations and $O(N)$ words. The raw entries
are at most $N^5$ by counting quadruples and using $g\le N$.
Thus every prefix and every term of the output formula is $O(N^8)$.
\end{proof}

\subsection{Summing the two pieces}\label{ap:split}
\begin{proof}[Proof of Lemma~\ref{res:decomposition}]
Through degree $N$, $x>T$ forces $a\le K$. On $x\le T$ exchange the
two pairs and sum independently over $x-y,y\ge1$ as in
Section~\ref{sec:cutoff}. Averaging gives~\eqref{eq:rational}.
On the tail take $X=z^a$, $Y=z^{a+b}$. The finite sum in the proof
sketch is $A(Y/X)X^x-(1+A(Y/X))Y^x$. Summing with weights $1-\phi(x)$
replaces $X^x,Y^x$ by $D(X),D(Y)$, giving~\eqref{eq:unweighted}.
With $Y$ fixed, $X\partial_X$ inserts $x-y$ into $X^{x-y}Y^y$ and
sends $A(Y/X)$ to $-B(Y/X)$. Multiplication by $a-b$ proves~\eqref{eq:weighted}.

Even above degree $N$, each part has weights in $[0,1]$ before
multiplication by $g\le n$. For the divisor function $\tau$, counting
factorisations of $n=ax+by$ and applying Cauchy--Schwarz gives
\[
 \sum_{k=1}^{n-1}\tau(k)\tau(n-k)
 \le\sum_{k\le n}\tau(k)^2
 \le n\sum_{h,u,v\le n}\frac{1}{huv}
 =n\left(\sum_{j\le n}1/j\right)^3 .
\]
Indeed, two divisors $hu,hv$ with gcd $h$ require $huv\mid k$.
\end{proof}

\section{Error bounds for the correction}\label{ap:samp}

\subsection{The radius and the unwanted coefficients}

Throughout this appendix $N\ge2^{32}$. Let $M$ be the least power of two
exceeding $\lceil3N/2\rceil$, so $3N/2<M\le4N$. For $0\le s<M$ set
\[
 \eta=\frac{2P+\proffset}{9M},\quad \xi=2\pi\eta,\quad
 w_s=s/M+\mathrm i\eta,\quad z_s=\mathrm e(w_s),\quad r=e^{-\xi}.
\]
For either correction $E(z)=\sum_{k\ge1}e_kz^k$, Appendix~\ref{ap:split}
gives $0\le e_k\le 8k^2\ln^3(2k)$ since $\sum_{j\le k}1/j\le2\ln(2k)$.
Absolute convergence and orthogonality of the $M$th roots select exactly
the indices $k\equiv n\pmod M$. Thus for $1\le n\le N$,
\begin{equation}\label{eq:inversion}
 \frac{r^{-n}}{M}\sum_{s=0}^{M-1} E(z_s)\mathrm{e}(-sn/M)
 = e_n+\sum_{v\ge1}r^{vM}e_{n+vM}.
\end{equation}
Put $\gamma=4\pi/(9\ln2)>2.003$. Then $r^M\le e^{-44}N^{-\gamma}$
and $r^{-N}=O(N^{\gamma N/M})$. For $v\ge1$ we have $k=n+vM\le5Nv$
and $\ln(2k)\le5v\ln N$. Hence the tail is at most
\[
 8\cdot5^5 N^2(\ln N)^3r^M\sum_{v\ge1}v^5 2^{1-v}
 \le 8\cdot5^5\cdot2164\, e^{-44}N^{2-\gamma}(\ln N)^3
 \le 1/64.
\]
The sum follows by applying $(x\,d/dx)^5$ to $2x/(1-x)$ at $x=1/2$.
The last step uses $\ln N\le1000N^{1/1000}$. Together the two tails
cost at most $1/32$.

\subsection{Streaming the active pairs}\label{ap:window}

For $1\le j<2K$ retain $s$ with $\|js/M\|\le\lambda$, where
\begin{equation}\label{eq:span}
 U=\max(\prspan,\prshift+\lfloor8P/7\rfloor),\qquad
 \lambda=\begin{cases}U/K&\prscale U\le K,\\1/2&\text{otherwise}.\end{cases}
\end{equation}
The first case holds for $N\ge2^{24}$ by comparison on successive
dyadic ranges of $P$. The $j$ arcs of radius $M\lambda/j$ about
$kM/j$ on the sample circle contain $2M\lambda+O(j)$ samples in total.
Summing gives $4MU+O(K^2+M\lambda)=4MU+O(N)$ active pairs.

Set $R_0=\lfloor M\lambda\rfloor$. Rounding $sj/M$ to
$k=\lfloor(2sj+M)/(2M)\rfloor$ assigns ties upwards. Thus the active
samples for turn $k$ are exactly $L_{jk}\le s\le H_{jk}$ with $s<M$, where
\[
 L_{jk}=\max\!\left(0,\left\lceil
 \frac{kM-\min(R_0,\lfloor M/2\rfloor)}j\right\rceil\right),\quad
 H_{jk}=\left\lfloor
 \frac{kM+\min(R_0,\lfloor(M-1)/2\rfloor)}j\right\rfloor .
\]
The source groups events $(j,k)$, $1\le j<2K$, $0\le k<2K$, by
$L_{jk}<M$. At sample $s$ it inserts the new events and removes those
with $H_{jk}<s$. Besides active visits there is at most one insertion
and one deletion per event, including empty intervals. The lists and
heads use $O(K^2+M)$ words.

The RAM reserves $4R_0+4K+1$ slots per $j$. Divide the local
slot number by $w_j=\lfloor2R_0/j\rfloor+1$ to get quotient $k$ and
remainder $s-L_{jk}$. Keep $s\le H_{jk}$ with $s<M$. Each active pair
occurs once since $k\le j$, every interval fits in $w_j$ slots and
$(j+1)w_j\le4R_0+2j$. This costs $O(KR_0+K^2)=O(NP)$ operations.
Each slot uses constant temporary space. Both orders give identical bins
because they add integer pairs exactly and round only the sums.

\subsection{Decay of the window}\label{ap:decay}
\begin{proof}[Discarded pairs in Theorem~\ref{res:window}]
Put $m=K-1$, $\beta=\pi\lambda$, $\delta=\prtilt\beta/16$ and $\tau=\sin\delta$. Set
\[
 \mathcal B(X)=\begin{pmatrix}1&\tau\\ \tau X&X\end{pmatrix},\qquad
 W(X)=\frac{\operatorname{tr}(\mathcal B(X)^m)}
              {\operatorname{tr}(\mathcal B(1)^m)},\qquad
 \Pr(T=K+h)=[X^h]W .
\]
The coefficients are nonnegative, sum to one and vanish beyond $m$.
Thus $|W|\le1$ and $|\dot W|\le m$ on the unit disk.
For $X=e^{2iz}$ choose $u$ with $\cos u=\cos z/\cos\delta$.
The trace and determinant give eigenvalues $e^{iz\pm iu}\cos\delta$, hence
\[
 W(X)=e^{imz}\frac{\cos(mu)}{\cosh(mt)},\qquad
 t=\operatorname{arcosh}(\sec\delta)\ge\delta
 \quad(t'=\sec\delta).
\]
For real $z$ and even $m$, the cosine quotient is the Dolph--Chebyshev
window~\cite[Eq.~(1)]{lynch} at $2z$ with parameter $\sec\delta$.

To bound the derivative as well, take $z=x+iy$ in the closed disk of
radius $1/K$ about $\pi j w_s$ for an inactive pair. Then $y\ge-1/K$
and $|\sin x|\ge\sin\beta-1/K\ge(599/600-1/256)\beta$ since
$\beta\le1/10$ and $K\beta\ge256$. Consequently
$\sin^2\delta\le(15\beta/16)^2\le(8/9)\sin^2 x$.
If $v=\operatorname{Im}u$ satisfied $|v|>3|y|$, the real and imaginary
parts of $\cos u\cos\delta=\cos z$ would give
\[
 \cos^2\delta=\cos^2x\frac{\cosh^2y}{\cosh^2v}
            +\sin^2x\frac{\sinh^2y}{\sinh^2v}
 <\cos^2x+\tfrac19\sin^2x\le\cos^2\delta .
\]
Thus $|\cos(mu)|\le e^{3m|y|}$ and
$|X^KW(X)|\le2\exp(-(2K+m)y+3m|y|-m\delta)\le2e^{6-m\delta}$.
With $\nu=\lfloor106U/25\rfloor$, we have $m\delta\ge\nu\ln2-1$
since $15\pi/(16\ln2)>106/25$. Also $|1-X|\ge|\sin x|\ge1/K$
throughout the disk, so $|A(X)|\le2K$. Cauchy's estimate for
$D(e^{2iz})$, whose derivative is $2\mathrm i\dot D(e^{2iz})$, gives
at the centre
\begin{equation}\label{eq:omitted}
 |D_j|\le4e^7K\,2^{-\nu},\qquad |\dot D_j|\le2e^7K^2\,2^{-\nu}.
\end{equation}
For $1\le b\le K$, $G_b=(1-r^b)^{-1}\le1+1/(b\xi)\le N/b$ as
$\xi N\ge12$. In each channel of~\eqref{eq:unweighted}--\eqref{eq:weighted},
the row and diagonal for layer $j$ together contribute at most
$8e^7 2^{-\nu}$ times
\[
 \sum_{b\le K} K^2\bigl(K(1+G_b)+G_b^2\bigr)
 \le\sum_{b\le K}(2KN^2+N^3/b^2)\le4N^3 .
\]
Both channels over fewer than $2K$ layers thus cost at most
$128e^7KN^3\,2^{-\nu}$ per sample.

\paragraph*{Precision after scaling.}
Write $L=\log_2 M$ and $h=\lceil P/2\rceil$. The program uses
\begin{equation}\label{eq:places}
 \begin{aligned}
 B_0&=4+\left\lceil \frac{126(2P+\proffset)N}{125M}\right\rceil,\\
 B_w&=\max\{B_0+\lceil\log_2(L+1)\rceil,4+L\}+4+3L .
 \end{aligned}
\end{equation}
Since $2\pi/(9\ln2)<126/125$, $r^{-N}2^{-B_0}\le1/16$.
Also $3N<2M$ gives $125B_0\le168P+6420$. With $U\ge17+8P/7$
this implies $18+3P+h+B_0\le\nu$. As $128e^7<2^{18}$, the omitted
part costs at most $2^{-B_0}$ per sample and $1/16$ after inversion.

For later use, $L\le P+1$, and $L=P+1$ gives $2N\le M$ and hence
$125B_0\le126P+4971$. Using the respective bounds for $L\le P$ and
$L=P+1$ in~\eqref{eq:places}, with
$\lceil\log_2(L+1)\rceil\le\lfloor P/20\rfloor+5$
since $P+2\le32\cdot 2^{\lfloor P/20\rfloor}$, gives
\begin{equation}\label{eq:work-sharp}
 500B_w\le2197P+30180 .
\end{equation}
\end{proof}

\subsection{Error propagation at an active pair}\label{ap:cost}

Let $I=I_j$, $J=J_j$ and $X=z_s^j$. Substituting $a=j$ on $I$ and
$a=j-b$ on $J$ in~\eqref{eq:unweighted}--\eqref{eq:weighted} gives
the respective count and gap contributions
\begin{equation}\label{eq:query-H}
 D_j\bigl(\mathcal S_{A,0}(I)-|J|-\mathcal S_{A,0}(J)\bigr),
\end{equation}
\begin{equation}\label{eq:query-C}
\begin{split}
 &\dot D_j\bigl(j\mathcal S_{A,0}(I)-K\mathcal S_{A,1}(I)\bigr)\\
 &\quad +D_j\bigl(j\mathcal S_{B,0}(J)-2K\mathcal S_{B,1}(J)
             -j\mathcal S_{B,0}(I)+K\mathcal S_{B,1}(I)\bigr).
\end{split}
\end{equation}
By~\eqref{eq:tail},
$D_j=X^KA(X)W(X)$ and
$\dot D_j=X^K((KA(X)+B(X))W(X)+A(X)\dot W(X))$.

\begin{lemma}\label{res:precision}
After $O(NP)$ preprocessing in $O(N)$ words, $W(X)$ and $\dot W(X)$
at any active pair take constant time to absolute error $2^{-\praccuracy P}$.
The interval routines achieve absolute errors $O(N^{-23/8})$ for $A$
and $O(N^{-19/8})$ for $B$, with the finer sample-dependent guarantee
in~\eqref{eq:interval-tolerance}.
\end{lemma}
\begin{proof}
Set $\omega=\mathrm e(1/M)$ and $v=(sj+R_0)\bmod M$. Activity gives
$v\le2R_0$ and $X=r^j\omega^{v-R_0}$. Round $j,v$ down to multiples
of the respective pitches
\[
 h_t=1+\left\lfloor\frac{K}{2^t(2P+\proffset)}\right\rfloor,\qquad
 a_t=1+\left\lfloor\frac{M}{13K\,2^t}\right\rfloor .
\]
For the resulting point $c_t$, telescoping gives
\[
 K|X-c_t|\le K\bigl((h_t-1)(1-r)+(a_t-1)|1-\omega|\bigr)\le2^{-t}.
\]
Each term costs at most $2^{-t}/2$ since $1-r\le3(2P+\proffset)/(4M)$,
$|1-\omega|\le13/(2M)$ and $3K^2\le2M$.
Use $r_0=\lceil P/10\rceil$, $p=2^{-r_0}$. Round $X$ on the fine
grid ($t=2r_0$) to $y$, then $y$ on the coarse grid ($t=r_0$) to $c$.
Thus $K|X-y|\le p^2$ and $K|y-c|\le p$. The row and column counts
$1+\lfloor 2K/h_t\rfloor$ and $1+\lfloor2R_0/a_t\rfloor$ are both
$O(P2^t)$ since $U=O(P)$.

\paragraph*{Taylor expansion on the two grids.}
Put $g=\praccuracy$, $D=10g+6=\prcoarse$, $d=D/2=\prfine$.
For $W$ use $(\chi_i,J_*)=(1,1)$, and for $\dot W$ use $(i,K)$.
Compute at the coarse and fine sites, respectively,
\[
 C_k(c)=\sum_{k\le i<K}w_i\chi_i\binom{i}{k}c^{i-k},\qquad
 \widetilde C_j(y)=\sum_{k=j}^{D-1}\binom{k}{j}C_k(c)(y-c)^{k-j}.
\]
Keep $k<D$ and $j<d$. The query evaluates
$\sum_{j<d}\widetilde C_j(y)(X-y)^j$.

On the unit disk Taylor's integral remainder for $v^i$ about $u$
after $b$ terms is at most $(i|v-u|)^b$. Thus the fine tail costs
at most $J_*p^{2d}$. For coefficient $j$, the coarse truncation costs
at most $J_*K^jp^{D-j}$ by applying the same bound to degree $i-j$
and using $\binom ij\le K^j$. Multiplying by $|X-y|^j$ and summing
gives total error at most $J_*(p^{2d}+p^D/(1-p))\le3J_*p^D
\le(3/4)2^{-gP}$ since $J_*\le2^{5r_0}$ and $r_0D\ge gP+5r_0+2$.

For arithmetic put $B=gP+2$, $E(b)=\lceil\log_2(4b+4)\rceil$.
The coefficient bounds $A_*=K(K+1)^{D+1}$ and $A'=D2^DA_*$
follow by the triangle inequality. Store the fine and coarse tables
with respective fractional bit counts
\[
 H=B+E(d)+E(A'+2)+4d+9,\qquad
 H+E(D)+E(2^D+A_*+1)+E(A_*+2)+2.
\]
Indeed, for factors bounded by $a,b$ with errors $u\le1$, the product
error before rounding is at most $(a+b+1)u$. Thus $E(a+b+1)$ guard
bits suffice per product and $E(n)$ per sum of $n$ terms, including
rounding (Appendix~\ref{sec:arithmetic}). Translation uses products
with binomial coefficients bounded by $2^D$ and powers bounded by one.
In the query each additional unit-disk factor costs $E(3)=4$ bits.
Reading and rounding a stored coefficient needs two guard bits.
Forming the displacement needs nine (two for reading radial powers
and phases, four for their product and three for subtraction).
These precisions give arithmetic error at most
$2^{-B}$, completing the window bound.

The recurrence of Appendix~\ref{ap:weight-arithmetic} takes $O(K^2)$
updates. Direct evaluation at $O(P^2N^{1/5})$ coarse sites uses $O(K)$
terms per site, and translation at $O(P^2N^{2/5})$ fine sites uses
$O(1)$ terms each. Even with polynomial overhead in $P$ this takes
$O(N)$ operations. The $2N+1$ radial powers and $M$ phases take
$O(NP)$ operations. Queries use fixed orders and hence constant time.

\paragraph*{Interval and sample errors.}
Let $u_w=2^{-B_w}$, $B_c=B_w+3P+12$ and
\[
 T_s=\sum_{j\ {\rm active}}
      \bigl((j+K)|\dot D_j|+(2j+3K+2)|D_j|\bigr).
\]
By positivity the tails defining $D_j,\dot D_j$ are bounded in modulus
by $A(e^{-j\xi})\le1/(j\xi)$ and
$B(e^{-j\xi})=(2\sinh(j\xi/2))^{-2}\le1/(j\xi)^2$.
Since $\xi N\ge12$ and $\sum_{j\ge1}j^{-2}\le2$,
$T_s\le6K(N/12)^2+14K^2 N/12$, so $1+T_s\le KN^2$.
Appendix~\ref{ap:far} uses the following error allowance per interval sum,
\begin{equation}\label{eq:interval-tolerance}
 \varepsilon_s=8(\tau_s+\mu_s)+2^{-B_c},\qquad
 \tau_s=\mu_s=\frac{u_w}{32(1+T_s)} .
\end{equation}
In particular $K(1+T_s)\le N^3$ gives $\prnodes K\,2^{-B_c}\le\mu_s$
as $32\cdot\prnodes\le2^{12}$. Also $B_w\ge3L$ gives
$\varepsilon_s=O(N^{-3})$, sufficient for both stated powers. In~\eqref{eq:query-H}--\eqref{eq:query-C} the coefficients
of the interval errors have total modulus at most $T_s$ over all
active layers. Even charging twice gives $2T_s\varepsilon_s\le17u_w/16$
since $2^{-B_c}\le(\tau_s+\mu_s)/2$.

Each packed term uses $B_t=B_w+h+5$ fractional bits.
By~\eqref{eq:work-sharp}, $B_t+10P+h+6\le gP$, so the arithmetic
in Appendix~\ref{sec:arithmetic} contributes at most $2^{-B_t}$ per
term, or $u_w/16$ for at most $2^{h+1}$ terms. Rounding the exact
integer sum to $B_w$ fractional bits adds at most $3u_w/4$ in complex
modulus. The total sample error is at most $(17/16+1/16+3/4)u_w\le2u_w$.
\end{proof}

\section{The interval tree in detail}\label{ap:box}
\subsection{A lattice basis shared by the children}

\begin{proof}[Proof of Lemma~\ref{res:basis}]
For a group starting after $b_0$, use coordinates
\begin{equation}\label{eq:lattice}
 (X,Y)=(b-b_0,C(bt-\ell)),\qquad C=4m^2,\quad (b,\ell)\in\mathbb Z^2.
\end{equation}
The group length is at most $2Rd$ since each block ratio, including
$K/d_4$, is at most $2R$. Thus the strip lies in the square
$|X|,|Y|\le W_0=2Rm=CH_m$.

Use a variant of planar Gauss reduction~\cite{kaib} for the norm
$L(u)=\max(|u_1|,C|tu_1-u_2|)$. Start with $u=(0,-1)$, $v=(1,0)$.
In the transformed coordinate attaining $L(u)$ (first in a tie),
subtract the nearest integer multiple of $u$ from $v$, giving $w$.
If $4L(w)<3L(u)$, repeat with $(w,-u)$. Otherwise return $(u,w)$.
The integer determinant stays one. Since $1\le L(u)\le C\le16N$
at every step ($m\le2K$ for $N\ge2^{32}$) and $(3/4)^3<1/2$,
$3(P+5)$ steps suffice. Clearing the denominator $32Km$ of $t$
makes comparisons and divisions integral. Both input lengths stay
at most $C$, the multiplier is at most $L(v)/L(u)+1$ in modulus,
and the inverse map therefore gives polynomially bounded integers.

Call the output vectors $u,v$. With the pivot coordinate first,
their images are $(x,y)$ and $(z,w')$. Then $|y|\le|x|$, $|z|\le|x|/2$
and $|w'|\ge3|x|/4$, so
$C=|xw'-yz|\ge|xw'|/3=L(u)L(v)/3$.
For $(b,\ell)=iu+jv$, put $c(v)=b_0(v_2-tv_1)$ and
$h(v)=2W_0L(v)/C$. Taking determinants gives
\begin{equation}\label{eq:box}
 |i-c(v)|\le h(v),\qquad |j+c(u)|\le h(u).
\end{equation}
Indeed $i-c(v)=(b-b_0)(v_2-tv_1)+(bt-\ell)v_1$.
Take integer intervals in~\eqref{eq:box}. If either is empty or a
singleton, clipping to the group and the strict strip leaves one
possibly empty progression. A vertical one has at most one point
since $2H_m<1$.

Otherwise keep the lower endpoints and round each positive width
(last minus first) up to a power of two. For the first width $a$
this gives $A+1\le2a\le4h(v)$, and similarly $B+1\le4h(u)$.
Thus $(A+1)(B+1)\le16h(u)h(v)\le192W_0^2/C=192R^2$.
Each enlarged interval stays within three radii of its centre.
The centre maps to $(b_0,tb_0)$ in the original coordinates, so
$C|bt-\ell|\le3h(v)L(u)+3h(u)L(v)\le36W_0$.
Clip to the group. Since $36H_m<1/2$, no retained $b$ occurs twice.
All prefixes share the same box.
\end{proof}

\subsection{Interpolation and inherited errors}\label{ap:far}

\paragraph*{Interpolation error.}
Set $J_m=16Km$, $x=2J_m(u-t)$ for angle $u$ in the cell centred at $t$.
For a far index $b$, $\|bt\|\ge H_m$. On $|x|\le D_0=8R$ the
argument $X=\mathrm e(bt+bx/(2J_m)+\mathrm i b\eta)$ has angular
displacement at most $R/(4m)=H_m/2$ turns. Minimising distance
along a ray gives $|1-\rho\,\mathrm e(\xi)|\ge|\sin(\pi\xi)|
\ge2\|\xi\|$ for $\rho\ge0$. Thus $|1-X|\ge H_m$.
Using $|X|\le1+|1-X|$, the summand $F=(b/K)^p V(X)$ is analytic
on the disk with bounds $C_A=4/H_m$, $C_B=12/H_m^2$.
For $n$ distinct nodes of modulus at most one and $|x|\le1$, Hermite's
contour formula~\cite[Chapter~11]{hermite} on $|z|=D_0$ gives
\begin{equation}\label{eq:contour}
 |F(x)-\mathcal I F(x)|
 \le C_V\frac{D_0}{D_0-1}\left(\frac{2}{D_0-1}\right)^n
 \le 2C_V(2R)^{-n}.
\end{equation}
Indeed, each node contributes at most $2$ in the numerator and
at least $D_0-1$ in the denominator. Since $H_m^{-1}\le4N$ and
$K(1+T_s)\le N^3$, we have
$2K C_V/\tau_s\le 2^{14}N^5 2^{B_w}\le (2R)^{\prnodes}$
by $14+5P+B_w\le\prnodes(1+\lceil P/10\rceil)$
from~\eqref{eq:work-sharp}. Using $n=\prnodes$ therefore costs
at most $\tau_s/K$ per term, also when interpolating a sum.

\paragraph*{The \prmatrix-bit certificate.}
Use rounded Chebyshev nodes (cf.~\cite{fong}) with $S=2^{19}$,
\[
 x_i=p_i/S-1,\qquad
 p_i=\operatorname{round}\!\left(S\left(1-\cos
 \frac{(2i+1)\pi}{2\cdot\prnodes}\right)\right),\qquad 0\le i<\prnodes .
\]
The integers in \leanname{Far.Wide.numerator} give distinct nodes $\pm r_i/S$, $1\le i\le47$,
$r_i>0$. Let $\mathcal L$ sum the absolute values of all monomial
coefficients of the Lagrange basis. Each node of pair $i$ contributes
\[
 D_i=\frac{(S+r_i)\prod_{j\ne i}(S^2+r_j^2)}
             {2r_i\prod_{j\ne i}|r_i^2-r_j^2|}.
\]
Indeed $(Sx\pm r_i)\prod_{j\ne i}(r_j^2-S^2x^2)$ has alternating
coefficients within each parity. Divide by its value at the node.
Exact integer division gives
\[
 B_*=2\sum_i\lfloor D_i\rfloor
 =344\,856\,113\,988\,150\,144\,580\,603\,376\,793\,832\,150 .
\]
Thus the total mass and its bit bound satisfy
\begin{equation}\label{eq:matrix-mass}
 2^{118}\le B_*\le\mathcal L\le B_*+94<2^{119},\qquad
 m_*=\left\lceil\log_2(\lceil\mathcal L\rceil+1)\right\rceil=\prmatrix .
\end{equation}

\paragraph*{Reuse and storage.}
For child scale $k$ and parent scale $m$, reuse the child data if
$k\mid m$ and $40k\le m$. The finer cell lies in one coarser cell,
and every index near at the parent is also near at the child since
$\|bt_{\rm child}\|\le36H_m+H_m/16+H_k/16<H_k$.
The source for interpolation is then the child group's near set.
Otherwise sum $d/d_2$ whole leaves. This ratio is bounded when
$m<40k$ since the scales are powers of two and either $k\le8192d_2$
or $k=d_3$ and $d_4<40d_3$, bounding $q$ absolutely.
Thus the $O(N)$ block and cell entries need $O(N)$ node vectors.
The explicit bound in \leanname{BlockSharp.lean} is $18\,944\,000N$
vectors of $\prnodes$ values, including all kernels, weights and
prefix subtractions.

For a block $(a,r]$ in a sibling prefix starting after $l$, subtract
from the source the difference of the parent near sets for the prefixes on
$(l,r]$ and $(l,a]$. Only newly far terms remain.
Each node job has error at most $2^{-B_n}$ per value, with
$B_n=B_c+P+m_*+2$. At most $N+2$ jobs contribute, so the exact
rational interpolation matrix gives coefficient error at most
$2^{m_*}(N+2)2^{-B_n}\le2^{-B_c-2}$.
Set coefficients of modulus at most $2^{-B_c-2}$ to zero and round
the other components to $B_c+2$ fractional bits. Empty corrections
then vanish exactly. Each nonempty correction costs at most
$\prnodes\,2^{-B_c}\le\mu_s/K$ on the unit disk, charged to one new
term. Add coefficients at equal scales exactly, retaining at most three
vectors in their original coordinates. Each term is charged at most once along its path.

Far terms therefore cost at most $(\tau_s+\mu_s)/K$ per index.
The complementary tables of Appendix~\ref{sec:lookup} fit the same
allowance, giving at most $\tau_s+\mu_s$ per piece. Two endpoints
use at most eight pieces. Adding $2^{-B_c}$ for final arithmetic
gives~\eqref{eq:interval-tolerance}. Empty intervals return zero
with positive denominator.

\section{Tables for the near terms}\label{sec:lookup}

We prove Lemma~\ref{res:near}. For each near set we need a difference
of two prefixes, evaluated at a query angle or at an interpolation
node. The same interpolation estimate applies to boxes, leaves and
arithmetic progressions.

\paragraph*{One interpolation bound.}
Write $r_0=\lceil P/10\rceil$ and use the inner order
\begin{equation}\label{eq:inner-order}
 n=1+\max\left(108,\left\lfloor(m_*+519)/5\right\rfloor\right)
  =\prorders,\qquad Q=6n=\prcq,\qquad \delta_*=(2R)^{-n}.
\end{equation}
For an analytic function bounded by $C$ on $|z|\le8R$, interpolate
at the $n$th roots of unity with sample errors at most $u$.
On $|z|\le1$ the error is at most
\[
  \tfrac32 C\delta_*+nu .
\]
Indeed, the factor in~\eqref{eq:contour} is bounded by
$\frac{8R}{8R-1}(\frac2{8R-1})^n\le\frac32\delta_*$.
Each coefficient is an average of rotated samples and hence changes
by at most $u$. This order lets us spend $384N^2\delta_*$ per point,
since
\begin{equation}\label{eq:inner-bound}
  384KN^2\delta_*\le 2^{-B_n-1}.
\end{equation}
Using $B_n=B_w+4P+m_*+14$ and $K\le2^{\lceil P/2\rceil}$, it suffices
that $(r_0+1)n\ge6P+\lceil P/2\rceil+24+B_w+m_*$. For $33\le P\le40$
the right side is at most $520+m_*$ by~\eqref{eq:work-sharp}.
In each further block of ten the upper bound increases by
$60+5+44=109$, while the left side increases by $n$.

\subsection{Prefixes in a box}

\paragraph*{Ordering a box.} Translate the box to $[0,A]\times[0,B]$ with
the dyadic widths $A,B$ of Appendix~\ref{ap:box}.
Put $D=(A+1)(B+1)$. The index of a point
$(x,y)$ is a constant plus $ax+by$. We show that at most $6D$ stored
orders suffice for all integer pairs $(a,b)$.

First suppose $a>0$. Sort the fractions $p/q$ with $1\le q\le B+1$
and $|p|\le A+1$. Choose the largest fraction at most $b/a$, using
$-(A+1)$ if there is none. For that fraction store the order by
\[
                 (B+1)(qx+py)+y .
\]
Indeed, for a difference $(i,j)$ with $j>0$, the sign of the score
difference is positive exactly when $-i/j\le p/q$. Since $-i/j$ is
on the list, this is equivalent to $ai+bj\ge0$. Horizontal differences
keep their sign. Thus the score preserves all strict comparisons and breaks ties. For $a<0$ reverse the order for $(-a,-b)$. For $a=0$
use $p/q=A+1$ and reverse if $b<0$.

Including reversals gives at most $2(B+1)(2A+3)\le6D$ orders.
One binary search selects the order. Two further searches find
the ranks at the lower and upper boundaries, counting all indices at
most the respective boundary and returning rank zero for an empty prefix. The difference of two
prefixes selects the indices in $(B_1,B_2]$,
including all ties at $B_2$ and none at $B_1$. For the $O(P^2)$ dyadic
shapes, $D=O(R^2)$, so sorting and storing all orders costs
$O(R^4P^{O(1)})$ operations and words. Each boundary needs
$O(\log R)$ comparisons and stores just the order index and rank.

\paragraph*{How small the actual phases are.}
For a sample or an interpolation node $t'$ in the cell put
\[
  Z(b,\ell)=2\pi i\bigl(b(t'+i\eta)-\ell\bigr).
\]
We need a sharper bound on the clipped box than the one used for
nesting. One of the two reduced basis vectors is horizontally
dominant in~\eqref{eq:lattice}. If the initial pivot in the last
reduction was vertical, the other vector has vertical component at
most half the pivot and norm at least three quarters of it, so it
is horizontally dominant. Call a horizontally dominant vector $v$.
For a clipped point, $|b-b_0|\le W_0$. The determinant against $v$
satisfies
\[
  |(bt-\ell)v_1+(b-b_0)(v_2-tv_1)|
            \le 6W_0 |v_1|/C
\]
by the enlarged box bound. Since $C|tv_1-v_2|\le|v_1|$,
this gives $|bt-\ell|\le7H_m$. Moving to $t'$ costs at most
$H_m/16$. We may consequently use $(29/4)H_m$ at $t'$.
It follows for every retained $b$ that
\begin{equation}\label{eq:local-phase}
  1/N\le |Z(b,\ell)|\le 2\pi K\eta+2\pi(29/4)H_m\le1/(16R).
\end{equation}
The left side uses $b\ge1$ and $2\pi\eta\ge1/N$.
For the right side, $H_m\le1/(1024R)$ and
$2\pi K\eta\le1/(56R)$ for $N\ge2^{32}$.
The last inequality follows by bounding $M$ below by $3N/2$
and comparing $R(2P+\proffset)$ with $\sqrt N$ on successive
dyadic ranges. The same estimate holds in the flat case.

\paragraph*{Phase coordinates.}
Let the corner of the box be $o$ and its integer axes be $u,v$.
Since $Z$ is linear, its value at $o+xu+yv$ is
$Z(o)+xZ(u)+yZ(v)$. Interchange axes, including their widths, if
$|AZ(u)|<|BZ(v)|$. Define
\[
 h=AZ(u),\qquad \alpha=Z(o)/h,\qquad \beta=BZ(v)/h,\qquad
 Z/h=x/A+\alpha+\beta y/B .
\]
In particular $|\beta|\le1$. All decisions are rational, as the
common factor $2\pi i$ cancels in the ratios and in the comparison
of squared moduli.

Put $\rho_*=(P+1)/R^2$. We will show that for $z=\alpha,\beta$,
\[
  |\operatorname{Re}z|\le32,\qquad
  |\operatorname{Im}z|\le4096\rho_* .
\]
First, the integer determinant gives
\[
  2\pi AB
   = \left|\operatorname{Im}(AZ(u)) Bv_1-
                  \operatorname{Im}(BZ(v)) Au_1\right|.
\]
The interval in~\eqref{eq:box} for the first coordinate
has radius $h(v)=2H_m L(v)$. Its integer width before enlargement
is at least $2h(v)-2$ and is positive in the box case.
Consequently $A\ge h(v)/2\ge H_m|v_1|$ and likewise
$B\ge H_m|u_1|$. With the choice of pivot, the determinant
identity now implies $|h|\ge\pi H_m\ge3H_m$.
Also $A|u_1|,B|v_1|\le24W_0$ by
$A\le4h(v)$, $B\le4h(u)$ and $L(u)L(v)\le3C$.

The lower corner in~\eqref{eq:box} lies within $h(v)$ and $h(u)$
of the two centre coordinates. Since $2h(v)\le A+2\le3A$
and likewise for $B$, its two offsets contribute at most $3|h|$
to $|Z(o)|$. The centre maps to $(b_0,tb_0)$ and the shift to $t'$
costs at most $2\pi H_m/16\le H_m/2$. Consequently, with $\xi=2\pi\eta$,
\[
 |Z(o)|\le K\xi+H_m/2+3|h|,\qquad
 |\operatorname{Re}Z(o)|\le(K+12W_0)\xi .
\]
The second bound uses $h(v)L(u)+h(u)L(v)\le12W_0$.
Now $K^2\xi\le P+33$ by $3N<2M$ and $2(P+33)\le43R$.
Since $m\le2K$, this gives $K\xi\le86H_m$ and $|\alpha|\le32$.
For $P\le60$ it also gives the imaginary bound, since $80\rho_*\ge1$.

For $P>60$ we have $W_0\le8K$. Indeed, for $m\le512R^2$ use
$K\ge 2^{5r_0-6}$ and $r_0\ge7$. For $m\le d_4$ use
$P\le2q+3$ and $r_0+\lfloor4q/5\rfloor\le q+1$.
These cover all three scales. Thus
\[
 K\xi/H_m=W_0K\xi/R^2\le8(P+33)/R^2\le13\rho_*\le1 .
\]
It follows that $|\alpha|\le7/2$. Each of $Z(o),AZ(u),BZ(v)$
has real part of modulus at most $192K\xi\le832\rho_*|h|$.
For $z=\alpha,\beta$ take the imaginary part of
$(zh)\overline h/|h|^2$. The bound is
$(1+7/2)832\rho_*\le4096\rho_*$.

\paragraph*{Rounding the key.}
Put $f=2^{\lfloor P/60\rfloor}$, so $R\le64f^6$.
Round the real and imaginary parts of $\alpha,\beta$ to multiples of
\[
    \epsilon=\frac{a_*}{8f}=\frac{1}{4096R^2f},\qquad a_*=\frac{1}{512R^2}.
\]
Write $\widehat\alpha,\widehat\beta$ for the rounded values,
$w=x/A+\widehat\alpha+\widehat\beta y/B$ and
$v_*=(\alpha-\widehat\alpha)+(\beta-\widehat\beta)y/B$.
Then $Z=h(w+v_*)$ and $|v_*|\le2\epsilon$.
For each parameter, the signed real and imaginary indices are
bounded in modulus by $(4096\cdot32+1)R^2f$ and
$(4096^2+1)(P+1)f$, including padding. Each of the four coordinates
contributes one factor of $f$, giving $O(R^4(P+1)^2 f^4)$ keys.

\paragraph*{The reserved progression.}
Reserve $|\operatorname{Re}w|\le a_*$. For any three reserved points
put $u_i=\operatorname{Re}w_i$. Affine cancellation gives
\[
 \left|\det(1,x_i,y_i)_{i=1}^3\right|
 = A\left|\sum_{\rm cyclic}u_1(y_2-y_3)\right|
 \le 2ABa_*\le 384/512<1 .
\]
The determinant is integral, so the points are collinear. Convexity
of the band and box includes all intervening lattice points. The
index is affine on this line and orders the points consecutively
(the score breaks ties). For each key and order, scan once, storing
the reserved subsequence and its cumulative count at every rank,
at most $2D+1$ entries. Two boundary counts select a consecutive
slice. For length at least two, its first two and last entries
determine the progression. Empty and singleton slices are immediate.
Prepare ranks for both axis orientations so that either pivot works.

\paragraph*{Summing the other points.}
As functions of $Z$, the two kernels have only a pole at zero inside
$|Z|<1$. With $\mathrm e(\xi)=\exp(2\pi i\xi)$ as above, it is
convenient here to use the ordinary exponential. Write
\[
  V(\exp Z)=a_2 Z^{-2}+a_1 Z^{-1}+G_V(Z),\qquad
  (a_2,a_1)=
  \begin{cases}(0,-1)&V=A,\\(1,0)&V=B.\end{cases}
\]
The values at zero are obtained after removing the singularity.
For example $E(Z)=(\exp Z-1)/Z$ extends with value one, and
$Z^2V(\exp Z)$ is $-Z\exp Z/E(Z)$ or $\exp Z/E(Z)^2$.
On $|Z|\le1/2$ these two analytic functions have modulus at most
eight, using $|E(Z)-1|\le1/2$ and $|\exp Z|\le2$.
Their derivatives at zero are bounded by 16, so $|G_V|\le96$
on $|Z|=1/2$. Interpolate $G_V$ at the $n$ equally spaced points
on $|Z|=1/(16R)$ with input precision
$\lceil\log_2((2R)^n n)\rceil$ fractional bits.
After rescaling, the common interpolation bound gives
$(96\cdot3/2+1)\delta_*\le192\delta_*$ on~\eqref{eq:local-phase}.

For an unreserved point put $z=v_*/w$. Then $|z|\le1/(4f)$,
hence $|z|^6\le1/(64R)$ since $R\le64f^6$.
Approximate $Z^{-d}$ by $(hw)^{-d}P_d(z)$ with
\[
  P_1(z)=\sum_{k=0}^{Q-1}(-z)^k,\qquad
  P_2(z)=\sum_{k=0}^{Q-1}(k+1)(-z)^k .
\]
Multiplying out these sums gives
\[
 (1+z)^dP_d(z)=1-(-z)^Q L_d(z),\qquad
 L_1(z)=1,\qquad L_2(z)=Q+1+Qz .
\]
Both remainders have modulus at most
$(2Q+1)|z|^Q\le32^n(64R)^{-n}=\delta_*$,
using $2Q+1=12n+1\le32^n$. By~\eqref{eq:local-phase}
the absolute errors are at most $N\delta_*$ and $N^2\delta_*$,
respectively.

For the reciprocal of $w^{d+k}$ use relative error at most
$\delta_*/(1+\sum_j|[z^j]P_d|)$. Upon expanding $P_d$ this adds
at most $\delta_*|hw|^{-d}$, since $|v_*/w|\le1$.
Use $|hw|^{-1}\le2N$ and the bounds on $G_V$ and the two
principal coefficients. The combined error per point is at most
$384N^2\delta_*$. The clipped weights $1,b/K$ have modulus at most
one. Summing over at most $K$ points fits~\eqref{eq:inner-bound}.

\paragraph*{Prefix data.}
For $v_*=v_0+v_1 y/B$, the coefficient of
$h^{-d}v_0^j v_1^{k-j}$ in the singular part is obtained from
\[
  [z^k]P_d(z)\binom{k}{j}
       \sum_{\rm prefix}' g(x,y)(y/B)^{k-j}\,w^{-d-k}.
\]
The prime excludes the reserved points, and the reciprocal in the
stored sum is the rounded value specified above. The three choices
$g=1,x,y$ restore either affine weight. Positive powers of $Z$ in the
regular interpolant yield analogous sums by two binomial expansions.
For each rounded key and each order, store the prefixes of these
fields. A difference of prefixes and a fixed polynomial evaluation
now use the actual displacements and scale. The table dimensions
for the two families are $2Q^2$ and $n^3$ per weight component,
including unused coefficient positions. In all, a prefix has
$3(2Q^2+n^3)=9\,830\,400$ complex fields.

\subsection{Partial leaves}
Order the leaf of width $d=d_2$ by $b=b_0+i$, $1\le i\le d$.

Let $\tau=t'+\mathrm i\eta$ and set
\[
 a_0=b_0\tau-\operatorname{round}(b_0t'),\qquad
 a_1=d(\tau-\operatorname{round}(t')),\qquad
 H_\ell=\frac1{512R^2},\quad G_\ell=\frac{H_\ell}{16R}.
\]
Round both coordinates of $a_0,a_1$ to the nearest multiple of
$G_\ell/2$. Denote the rounded numbers by $\widehat a_0,\widehat a_1$.
For each index put
\[
 C_i=\widehat a_0+\widehat a_1 i/d,\qquad
 \ell_i=\operatorname{round}(\operatorname{Re}C_i),\qquad
 w_i=C_i-\ell_i .
\]
The phase $b\tau$ is congruent modulo $\mathbb Z$ to
$w_i+G_\ell(x+y i/d)$, where $x=(a_0-\widehat a_0)/G_\ell$,
$y=(a_1-\widehat a_1)/G_\ell$ and $|x|+|y|\le1$.

Reserve a point if $|\operatorname{Re}w_i|\le H_\ell$.
A half-integer tie is outside this band. For three reserved pairs
$(i,\ell_i)$ the integer determinant of the two differences has
modulus at most $4dH_\ell<1$, since $d\le2R^2$. Thus the pairs are
collinear. The strip and index interval are convex, so all intermediate
lattice points on this line are present. A prefix stores the empty,
singleton or progression case and the indices needed to recover the
first two and last points. The resulting integer lifts are affine
along the progression. Its exponents have modulus at most
$2\pi(K\eta+H_\ell+G_\ell)\le1/(16R)$ for $R\ge16$.

\paragraph*{Stable coefficients at a leaf.}
At an unreserved point interpolate $V(\mathrm e(w_i+G_\ell z))$
at the $n$th roots of unity, with coefficients $c_{ij}$ for $0\le j<n$.
On $|z|\le8R$ the real part of $w_i+G_\ell z$ stays at least
$H_\ell/2$ from every integer. Appendix~\ref{ap:far} gives
$C_A=4/H_\ell$ and $C_B=12/H_\ell^2$, at most $192N^2$ since
$H_\ell^{-1}\le4N$. Thus the analytic error on $|z|\le1$ is at
most $2C_V\delta_*$.

Store the prefixes of $c_{ij}(i/d)^{j-h}$ and their products
with $i$ for $0\le h\le j<n$, inserting zeros at reserved points.
The binomial expansion of $(x+y i/d)^j$ recovers both affine weights,
using $b/K=b_0/K+i/K$. For each $j$ the absolute sum of the query
multipliers is $(|x|+|y|)^j\le1$. Thus an error $u$ in each stored
increment costs at most $2dnu$ in a prefix. Integer addition at
a common scale is exact.

In detail, with $\lg^+ a=\lceil\log_2 a\rceil$ use
\[
 B_\ell=B_n+\lg^+d+\lg^+n+3,\qquad B_{\rm in}=B_\ell+3+\lg^+d .
\]
Compute samples to error $2^{-B_{\rm in}}$ and rotations to
$B_{\rm in}+8+2P$ fractional bits. The sampled modulus is at most
$2^{8+2P}$, so each product and hence each average has error at most
$3\cdot2^{-B_{\rm in}}$. Multiplication by $i$ costs at most a
factor $d$. Rounding the result with $B_\ell+1$ fractional bits
leaves an error at most $2^{-B_\ell}$ in each stored increment.
This contributes at most $2^{-B_n-2}$ to a prefix. The analytic
error for the unreserved terms and the progression error for the
reserved terms share the allowance in~\eqref{eq:inner-bound},
since their cardinalities sum to at most $K$.

\subsection{One table for both short and long rows}
A line may exceed $R^2$ terms. Its length enters only as a prefix address.

\begin{lemma}\label{res:progression}
For a progression of $L+1$ points as above, including the clipped
rows of Lemma~\ref{res:basis}, the lookup error is at most
$384(L+1)N^2\delta_*$. With $O(KR^2P)$ stored records, each
lookup takes a bounded number of word operations.
\end{lemma}

\begin{proof}
After clipping, the exponent is $Z_i=\alpha+\beta i$ for
$0\le i\le L$ with $1/N\le|Z_i|\le1/(16R)$ and an affine weight
of modulus at most one. On a reserved leaf line this follows from
the affine dependence of the integer lift on the line parameter.
For the regular part, multiply the polynomial of degree at most $n-1$
by the affine weight and use the prefixes of powers through degree $n$.
Use $S_j(0)=0$ and $S_j(i+1)=S_j(i)+i^j$, with $0^0=1$.
A singleton requires just one evaluation.

For a longer progression the step in $b$ is a nonzero integer,
so $|\beta|\ge2\pi\eta\ge1/N$. Choose $i_0$ nearest to
$-\operatorname{Re}(\alpha/\beta)$, clamped to $[0,L]$.
Isolate its two inverse powers. On either nonempty side put
$i=i_0\pm k$ and $z=(\alpha+\beta i_0)/(\pm\beta)$.
Then $\operatorname{Re}z\ge-1/2$. This includes the case of a
clamped endpoint, since the side pointing outside the interval is
then empty. For the weight $c+ek$ use the four prefix families
\[
 \sum_{k=1}^s k^p(z+k)^{-d},\quad d=1,2,\quad p=0,1,\quad s\le K .
\]
Each is scaled by $(\pm\beta)^{-d}$. We bound the error for the two components of the affine
weight together, using the original weight at each point.

Choose the power of two $B_0$ satisfying
\[
 B_0\le\max(1,|\operatorname{Re}z|,|\operatorname{Im}z|)<2B_0 .
\]
Since $|z|\le N$, the exponent of $B_0$ is in $[0,P]$.
Round each coordinate of $z$ on a mesh of width $h=B_0/(128R)$
to get $z_0$. The two integer coordinates of $z_0/h$ lie in
$[-257R,257R]$ and $|z-z_0|\le h$.
We have $|z+k|\ge k/2$ and $|z|\le|z+k|+k\le3|z+k|$.
Thus $|z+k|\ge B_0/3$ and, for $|u-z_0|\le B_0/16$,
\[
 |u+k|\ge |z+k|/2\ge1/4 .
\]

For each centre, tabulate the prefix sums at the $n$ points
$u=z_0+h\omega^a$, rounding $(u+k)^{-d}$ to relative error at most
$\delta_*/(2n)$. This uses $\lg^+\lceil (2R)^n 2n|u+k|^d\rceil$
fractional bits. At unused entries where $|u+k|<1/4$ store zero.
For an actual lookup the preceding inequality excludes this case.
The prefixes store the values multiplied by $1$ and by $k$ at
the common precision
\[
 B_{\rm row}=(1+r_0)n+\lg^+(2n)+2(P+3)+1+P .
\]
Interpolation commutes with the prefix sum. After rescaling by $h$,
the disk above has radius $8R$. Applying the common bound with
$C=(2/|z+k|)^d$ and $u\le C\delta_*/(2n)$ gives an error of at most
$2\delta_*(2/|z+k|)^d$ per increment before weighting.

Combine both prefix families before taking absolute values, so
$|c+ek|\le1$. Restoring $(\pm\beta)^{-d}$ replaces $2/|z+k|$ by $2/|Z_i|\le2N$. With the coefficient bounds used
for the regular part, the total error is at most
\[
 (L+1)\bigl(192+16(2N)^2+32(2N)\bigr)\delta_*
 \le384(L+1)N^2\delta_* .
\]
There are $(P+1)(514R+1)^2(K+1)$ records per fixed family,
including the empty prefixes. Retrieving the two sides, handling
the centre and evaluating fixed-degree polynomials all take
constant time. The common factor $2\pi\mathrm i$ cancels in
$\alpha/\beta$, so the decisions about the index, scale and centre
use rational comparisons.
\end{proof}

\subsection{From the table entries to an interval}\label{ap:interval-arithmetic}

For a rational angle $t'=x/d$, the complex integer with coordinates
\[
  \bigl(-b(2P+\proffset)d,\;9M(xb-\ell d)\bigr)
\]
times $2\pi/(9Md)$ gives $Z(b,\ell)$. For queries $d=M$, and at node
$i$ in cell $j$ use $(x,d)=(2^{20}j+p_i,2^{20}J_m)$.
The pivot, key and closest progression point depend only on rational ratios.

Store complex fractions with a common denominator. At precision $a$
a bound $C$ controls the target modulus by $C$ and the error by
$C2^{-a}$. Exact fraction operations propagate $C_1+C_2$ for addition
and $3C_1C_2$ for multiplication by the triangle inequality.
Using the largest stored coordinates, indices and lifts gives one
bound for all queries. Taking $a=b+\lceil\log_2(4C+4)\rceil$
ensures error at most $2^{-b}/4$. During construction, of the node
allowance $2^{-B_n}$, half covers~\eqref{eq:inner-bound}, one quarter
covers stored values including leaf increments, and the last quarter
covers evaluation to $B_n+2$ fractional bits.

For a query let $c=B_c+7$ and $u_j=2^{-j}$. The analytic and
storage allowance from Appendix~\ref{ap:far} is $8(\tau_s+\mu_s)$.
There are at most eight pieces at the two endpoints. For each
progression, evaluating the isolated inverse powers at precision
$c+1$ costs at most $(8+16)u_{c+1}$, using the bounds on the
two principal coefficients. The rotations for the two side sums
use the additional bits just described and cost at most
$(8+16)u_{c+1}/4$ per piece. A singleton and the regular part of
a progression each have allowance $u_c/4$ per piece. Finally
the sum of the bounds for the box expressions at both endpoints
is used for a single allowance $u_c/4$. Thus the remaining error
is bounded by
\[
  192u_{c+1}+48u_{c+1}+2u_c+2u_c+u_c/4
     =(124+1/4)u_c\le 2^{-B_c}.
\]
This proves the last term of~\eqref{eq:interval-tolerance}.

The number of rational additions and multiplications along any
single evaluation is bounded independently of $N$. The exponents
in these operations are bounded by constants depending only on
$n,Q$ and the outer order. Numerators, denominators and propagated
bounds are polynomial in $N$ since the inputs are, so they all
fit in $O(P)$ bits. Long sums over an entire prefix are stored
separately as integers at a common scale.

\subsection{Total construction cost}
With the interpolation orders of~\eqref{eq:inner-order} fixed,
each record contains a constant number of fields. For example, for
the box fields one common number of fractional bits suffices. Put
\[
 v=64+5P,\qquad h_0=(2v+2)(Q+n+2),\qquad
 g_{\rm box}=\max_{d=1,2}\lg^+\left(1+\sum_j|[z^j]P_d|\right).
\]
The implementation uses
$B_{\rm box}=v+((1+r_0)n+g_{\rm box}+h_0+1)+2h_0$.
Here $v$ covers the basic dyadic coordinates and $h_0$ their powers.
The absolute coefficient sums of $P_1$ and $P_2$ are
$Q$ and $Q(Q+1)/2=295\,296$. Hence $g_{\rm box}=19$.
In particular $B_{\rm box}=O(P)$ for every stored field.
The four families of bit widths can be read together in
\leanname{FastCatalogBits.lean}.

For leaves the two real grid indices are bounded in modulus by
$8193R^3$ and $16385R^5$, respectively, by $d\le2R^2$.
The first imaginary index is bounded by $16385$ using
$K\eta\le R^{-3}$, and the second is fixed by $d\eta$.
The bound on $K\eta$ follows from $M\ge3N/2$ and the definition
of $R$ on each dyadic range starting at $N=2^{32}$.
Thus $O(R^8)$ keys suffice. Counting the shapes and scales as
well as the prefixes gives the following bounds.
\[
\begin{array}{lrrr}
 &\text{Keys over all shapes or scales}&\text{Orders per key}&
       \text{Total records}\\ \hline
 \text{Boxes}& O(P^4R^4 f^4)&O(R^2)&O(P^4R^8 f^4)\\
 \text{Leaves}&O(R^8)&1&O(R^{10})\\
 \text{Progressions}&O(PR^2)&1&O(PKR^2)
\end{array}
\]
For boxes the $O(P^2)$ shapes multiply the key count, and each
order has $O(R^2)$ prefixes. Leaves also have $O(R^2)$ prefixes.
The record counts are respectively $O(P^4N^{13/15})$, $O(N)$ and
$O(PN^{7/10})$, using $8/10+4/60=13/15$. Polynomial factors in $P$
are affordable for boxes and progressions. At leaves direct indexing
and one extension per prefix, including unused keys, take $O(P)$
operations per record by Appendix~\ref{sec:arithmetic}. Together
with the boundary ranks and the tree estimate of
Appendix~\ref{ap:far}, these bounds prove Lemma~\ref{res:near}.

\section{Computing the contributions of all poles}\label{ap:roots}
\subsection{Collecting Laurent coefficients at one denominator}

In~\eqref{eq:rational} write $j=a+b$, so $a<j<2a$.
For each $d<4K$, enumerate the pairs with $d\mid a$, then those
with $d\mid j$ and $d\nmid a$, once for all roots
$\rho=\mathrm e(u/d)$ of order $d$.
Iterating over multiples costs $O(K^2/d)$ per $d$ and $O(K^2P)$
in total. At $z=\rho\exp(-v)$ the singular factors expand as
\[
 A(z^k)=\frac1{kv}-\frac12+\frac{kv}{12}+O(v^2),\qquad
 B(z^k)=\frac1{k^2v^2}-\frac1{12}+O(v).
\]
For $d\nmid k$ write $A_k=A(\rho^k)$, $B_k=B(\rho^k)$.
Then $A(z^k)=A_k-kvB_k+O(v^2)$ and $B(z^k)=B_k+O(v)$.
Multiplying gives the following coefficients before weighting the
$S_H$ columns by $\phi(a)$ and the $S_C$ columns by $\phi(a)(2a-j)$.
\[
\begin{array}{c|cc|ccc}
 &p_1(S_H)&p_2(S_H)&p_1(S_C)&p_2(S_C)&p_3(S_C)\\ \hline
 d\mid a,\ d\nmid j&A_j/a&0&-jB_j/a^2&A_j/a^2&0\\
 d\nmid a,\ d\mid j&A_a/j&0&B_a/j&0&0\\
 d\mid a,\ d\mid j&-\frac1{2a}-\frac1{2j}&\frac1{aj}
 &\frac{j}{12a^2}-\frac1{12j}&-\frac1{2a^2}&\frac1{a^2j}
\end{array}
\]
The last row is independent of $u$. In the first two rows, collect
scalar multipliers by the regular index $k\bmod d$. Keep separate
arrays for orders one and two of each column, including the zero
variable part for order two of $S_H$. Only order one of $S_C$ uses $B$.

\subsection{Convolution over reduced residues}

Given a weight array $W$ and kernel $V$, group $k/d$ for
$0<k<d$ by reduced denominator $e\mid d$, $e>1$.
On $U_e=(\mathbb Z/e\mathbb Z)^\times$ put
$X(h)=W_{(d/e)h^{-1}}$ and $Y(h)=V(\mathrm e(h/e))$. Then
\[
 (X*Y)(u)=\sum_{h\in U_e}X(h)Y(h^{-1}u)
          =\sum_{v\in U_e}W_{(d/e)v}V(\mathrm e(uv/e)).
\]
Sum the results at $u\bmod e$ and add the common poles (the only
case when $d=1$) before packing
$P_\nu(\rho)=p_\nu(S_H,\rho)+\mathrm i p_\nu(S_C,\rho)$.

As in Platt's character sums~\cite[Lemma~6.1]{platt}, use cyclic coordinates
on the unit groups. Appendix~\ref{sec:arithmetic} supplies constant-time
lookups in both directions and for inversion. Since
$\sum_{e\mid d}\varphi(e)=d$, the convolutions cost $O(dP)$
at each $d$. Combining their outputs costs $O(d\tau(d))$ for
divisor count $\tau$. Both sum to $O(NP)$ by
$\sum_{d\le X}\tau(d)\le X\sum_{k\le X}1/k$.

\subsection{Spreading a root to a uniform grid}\label{ap:grid}

For $g=\gcd(a,j)$ the phases of all common roots sum to
$g{\bf1}_{g\mid n}$. Thus the third order in~\eqref{eq:residues}
requires only a gcd scan and a divisor sum, both within $O(NP)$.
Accumulate
\[
 C_g=\sum_{\substack{a<j<2a,\ a<2K\\\gcd(a,j)=g}}
 \frac{\phi(a)(2a-j)g}{2a^2j}.
\]

\begin{lemma}\label{res:mass}
For either column alone and for the packed columns,
the sums $M_\nu=\sum_\rho|P_\nu(\rho)|$ over distinct roots satisfy
\[
 M_1\le768N^2,\qquad M_2\le160NP,\qquad M_3\le100P^2.
\]
\end{lemma}
\begin{proof}
Write $H_m$ for the harmonic number in this subsection.
Over the $a$th roots with $\rho^j\ne1$, the values $\rho^j$ run
through the nontrivial $(a/g)$th roots $g$ times. Pairing conjugates
and using $|1-\mathrm e(k/m)|\ge4k/m$ for $1\le k\le m/2$ gives
$\sum|A_j|\le aH_{4K}/2$ and $\sum|B_j|\le a^2/(4g)$
by $\sum k^{-2}\le2$. The same holds with $a,j$ exchanged.
In the weighted table $j(2a-j)\le a^2$, so the first two orders
per pair cost at most
\[
 2g+(a+j)H_{4K}/2+(a^2+j^2)/(4g)\le32K^2,\qquad
 g/a+H_{4K}/2\le1+H_{4K}/2,
\]
including the common roots. For the second bound, the common roots
cost at most $g/(aj)+g(2a-j)/(2a^2)\le g/a$ as $j\ge3$.
At most $4N$ pairs thus give
$M_1\le128N^2$ and $M_2\le4N(1+H_{4K}/2)$.
Order three costs at most $g/a^2$ per pair. For $a=gh$ there
are fewer than $h$ choices $j=a+gk$, giving at most
$\sum_{g,h\le2K}1/(gh)=H_{2K}^2$ in total.
Use $H_{4K}\le1+\ln(4K)\le4P$ to conclude.
\end{proof}

\paragraph*{Interpolation margin.}
Use a uniform grid for the two remaining Fourier sums
with nonuniform frequencies~\cite{r6}, separate from the correction.
Set
\begin{equation}\label{eq:pole-grid}
\begin{aligned}
 L_*&=2^{\lceil\log_2N\rceil},& Q_*&=4L_*,&
 x_*&=N/L_*,& n_0&=\lceil N/2\rceil,\\
 t_0&=\left\lceil\frac{(\prspreadBase+\prspreadSlope x_*)P}{\prspreadDiv}\right\rceil,
 &t&=t_0+\prspreadPad .
\end{aligned}
\end{equation}
Write $Q_*u/d=j+x$ with $j$ integral and $0\le x<1$.
At $x$, interpolate $y\mapsto\mathrm e(-(n-n_0)(j+y)/Q_*)$
from nodes $1-t,\ldots,t$. This gives the phase $\rho^{-(n-n_0)}$
up to error
\[
 (\pi x_*/4)^{2t}\frac{(t!)^2}{(2t)!}
 \le 2t(\pi x_*/8)^{2t}=: \varepsilon_t .
\]
Indeed, project onto the direction of the error and use the real
interpolation remainder. The angular frequency is at most $\pi x_*/4$,
the distance product on either side is at most $t!$, and
$4^t\le 2t\binom{2t}{t}$ by induction.

For $1/2<x_*\le1$,
\[
 (1+5x_*)\ln(8/(\pi x_*))
 \ge(1+5x_*)\left(0.93-\frac{2(x_*-1)}{x_*+1}\right)
 \ge5.58\ge4\cdot2.011\ln2 .
\]
Use $\ln(8/\pi)\ge0.93$, $\ln x_*\le2(x_*-1)/(x_*+1)$,
then clear denominators and use $(1-x_*)(535x_*-265)\ge0$.
With $y=\ln N$, $2t_0\le2P\le10y$ and $P\ln2\ge y$, this gives
$\varepsilon_{t_0}\le10yN^{-2.011}$.
The $\prspreadPad$ extra nodes on each side reduce this bound by a
multiplicative factor at most $21(2/5)^{40}$.
Lemma~\ref{res:mass} gives $M_1+NM_2\le4000N^2y$ since
$H_{4K}\le1+\ln(4K)$. Thus
\begin{equation}\label{eq:pole-margin}
 (M_1+NM_2)\varepsilon_t
 \le40000\cdot21(2/5)^{40}y^2\exp(-11y/1000)\le1/32 ,
\end{equation}
using $y/1000\le\exp(y/1000)$.

\paragraph*{Two scans.}
For each $\nu=1,2$ start with a zero array of length $Q_*$.
Add $P_\nu(\rho)\rho^{-n_0}L_k(x)$ at $(j+k)\bmod Q_*$
for every root and node, where $L_k$ is the Lagrange weight.
Let $Y_\nu(n)$ be the negative-sign Fourier transform of this array
at $(n-n_0)\bmod Q_*$. For each root the shift restores the phase
$\rho^{-n_0}\rho^{-(n-n_0)}=\rho^{-n}$ up to interpolation error.
Splitting the product at $k$ gives
\[
 L_k(x)=F_{k+t-1}(x+t-1)F_{t-k}(t-x),\qquad
 F_i(y)=\prod_{q=0}^{i-1}\frac{y-q}{q+1}.
\]
For $x=p/d$ scan once for each $a\in\{p+(t-1)d,td-p\}$,
starting at $z_0=2^{B_{\rm in}'}$ and forming
$z_{i+1}=\lfloor z_i(a-id)/((i+1)d)\rfloor$ for $0\le i<2t-1$.
Each step loses at most one unit in the last place. A product of
$r$ consecutive absolute ratios is at most $(2t)^r/r!$. Summing
over all suffixes gives $e^{2t}\le2^{6t}$ for each exact factor
and for its error in units of the last place. For the two factors
of lengths $i$ and $r-i$, use $1/(i!(r-i)!)=\binom ri/r!$.
Hence $|L_k|\le (4t)^r/r!\le e^{4t}\le2^{8t}$ and multiplying
the two approximations gives error at most $2^{12t+2-B_{\rm in}'}$.

\paragraph*{Precision and storage.}
For $s=\log_2 Q_*$ take
\[
 B_F=2s+(12P+179)+(P+9),\qquad B_{\rm in}'=B_F+12t+5P+26 .
\]
The shifted sources at precision $B_{\rm in}'$ have modulus at most
$2^{3P+13}$ by Lemma~\ref{res:mass}. Their error of one last place
and the scan bounds give at most $2^{12t+3P+16-B_{\rm in}'}$ per update.
Sum products exactly at $3B_{\rm in}'$ fractional bits.
Fewer than $16N$ sources with $2t\le2(P+20)$ updates each give
error at most $2^{-B_F}$ per position. Rounding once to $B_F$ bits
leaves error at most $2\cdot 2^{-B_F}$ per transform input.
For $C_g$ use $B_F+2P+6$ fractional bits for the window weights.
A tail sum and one integer division cost at most
$(K+1)2^{-B_F-2P-6}$ per pair, hence at most $2^{-B_F}/4$
per $C_g$ before rescaling.

Use $16P$ batches of $\lfloor N/P\rfloor+1$ slots, reusing $O(N)$
temporary words per batch. Global slot $i\ge0$ has denominator
$1+(i\bmod(4K-1))$ and unit rank $\lfloor i/(4K-1)\rfloor$.
Give ranks at least $\varphi(d)$ zero weight.
This covers all sources since $(4K-1)^2\le16N$.
Enumerate $gm\le N$ as in Appendix~\ref{ap:geometry}.
Combine the transform values as
$Y_1(n)+nY_2(n)+\mathrm i n^2\sum_{g\mid n}C_g$.
Appendix~\ref{sec:arithmetic} bounds the arithmetic error including
rescaling to $B_w$ by $1/16$, giving $3/32$ with~\eqref{eq:pole-margin}.

\section{Arithmetic and precision}\label{sec:arithmetic}

We analyse the large branch with $N\ge2^{32}$.
We measure errors after decoding the stored integers. All integer
numerators below are computed exactly within the indicated widths.

\subsection{Integer arithmetic}\label{ap:digits}

\begin{lemma}\label{res:arithmetic}
After $O(N)$ instructions and $O(N)$ words of shared setup, multiplication,
division with remainder and leading-bit location on $cP$-bit integers
take constant word time and $O(P)$ bit operations for each fixed
positive integer $c$.
\end{lemma}

\begin{proof}
Compute $P$ by shifting. For $N\ge2^{32}$ let $b=\lfloor P/4\rfloor$,
$U=2^b$. Tabulate all digit products $ij$ for $0\le i,j<U$ by rowwise
addition, digit lengths by shifting and $\lfloor U^2/H\rfloor$ for
$U\le H<2U$ by at most $U$ subtractions apiece. This takes
$O(U^2+UP)=O(N)$ steps. Use $N$ cells for products
and another $N$ for quotients and lengths, giving $3N+2$ cells
with output and headers.
A word has at most $5a$ digits, so scanning for the leading bit
and summing shifted digit products modulo $2^w$ take constant time.
The latter gives the signed or unsigned answer whenever it fits.

For $0\le A<2^{cP}$ and $0<D<2^{cP}$ set $V=2^{\lfloor\log_2 D\rfloor}$,
$H=\lfloor UD/V\rfloor$, $p=\lfloor U^2/H\rfloor$, $s=UV$.
Then $U\le H<2U$ and $|s-Dp|\le2V$, since
$U(s-Dp)=V(U^2-Hp)-p(UD-HV)$ and the two terms lie in
$[0,2UV)$ and $[0,UV)$. Newton's reciprocal step~\cite[Section~4.2.2]{brent}
$(p,s)\gets(p(2s-Dp),s^2)$ squares the residual and the denominator.
After $k=\lceil\log_2(8c)\rceil$ steps,
$0\le A(s-Dp)/s\le A(2/U)^{2^k}<1$ since $b-1\ge P/8$.
Thus $\lfloor Ap/s\rfloor$ is a shift and needs at most one upward
correction by testing the remainder. The final denominator is
$(UV)^{2^k}$ and $Ap$ fits in $(c+(c+1)2^k)P$ bits. All intermediate
widths are $O(P)$ as $k$ is fixed. For signed floor division correct
the sign-adjusted quotient when the signs differ and the remainder
is nonzero. The bit bound follows from the per-instruction charge.
\end{proof}

\subsection{Fourier transforms and the unit groups}

\begin{lemma}\label{res:transform}
The transforms and group lookups of Theorem~\ref{res:poles}, including
setup, take $O(NP)$ time and $O(N)$ words. The group convolutions
attain the required absolute precision with $O(P)$ bits per real component.
\end{lemma}

\begin{proof}
\paragraph*{Unit coordinates.}
For moduli below $X=4K$, tabulate least prime factors by trial division
and link each modulus to the cofactor after removing the full prime
power. This costs $O(X^2)$ and lists each factorisation in $O(P)$ steps.
For each prime $p<X$, find a generator $g$ of the cyclic group
$\mathbb F_p^\times$ by testing $g^{(p-1)/\ell}\not\equiv1\bmod p$
for every prime $\ell\mid p-1$. Even testing all candidates uses at most
$\sum_{p<X}(p-1)\omega(p-1)\le X\sum_{p<X}\log_2 p\le2X^2$
tests of $O(P)$ operations each, where $\omega$ counts distinct prime
factors. The last inequality follows by bounding the product of primes
in $(\lceil m/2\rceil,m]$ by $\binom{m}{\lfloor m/2\rfloor}$ and
inducting on $m$ (for odd $m$ this binomial is at most $2^{m-1}$).

For odd $p$ use $g^{p^k}(1+p)$ modulo $p^{k+1}$. The first factor
has order $p-1$ by Euler's theorem and reduction modulo $p$.
The second has order $p^k$ by the binomial expansion, which increases
the valuation of the difference from one by one per $p$th power.
Likewise $5$ has order $2^{a-2}$ modulo $2^a$ for $a\ge3$, generating
the residues congruent to one modulo four. Adjoin $-1$ and handle
$2,4$ directly. Tabulate powers and their indices. The Chinese
remainder theorem now gives mixed-radix indices in both directions
and inversion by coordinate negation, in $O(P)$ time per residue and
$O(X^2)$ total words.

\paragraph*{Transform cost.}
Lengths one and two are immediate. For $n>2$ use Bluestein's
identity~\cite{r4} with $z=\mathrm e(1/(2n))$, $J=2^m$,
$m=\lceil\log_2(2n)\rceil$. Convolve $a_i=x_i z^{i^2}$ (zero-padded
from $n$) and $b_j=z^{-(j^2+n^2)}$ cyclically at length $J$ by radix-two
transforms~\cite{r5}. Return $z^{k^2}(a*b)_{n+k}$ for $0\le k<n$.
Indeed $1\le n+k-i<2n$ and $i^2+k^2-(n+k-i)^2-n^2\equiv2ik\bmod 2n$.
Read $-k\bmod n$ for the opposite sign.

On $s=\varphi(e)=\prod_i n_i$ units, character orthogonality gives
convolution by two forward passes over the axes, pointwise multiplication
and a reverse pass divided by $s$. Axis $i$ shares $O(n_iP)$ phase
setup among $s/n_i$ lines, then takes $O(s\log n_i)$ operations for
$n_i>1$. Since $\sum_{n_i>1}n_i\le s$ and $\sum_i\log_2 n_i=\log_2 s$,
this costs $O(sP)$ with $O(s)$ reusable words. Summing over
$e\mid d$, $d<X$, uses $\sum_{e\mid d}\varphi(e)=d$.

\paragraph*{Precision across axes.}
Write $q(D)=\lceil\log_2(4D+4)\rceil$. Each nontrivial axis contributes
at most one unit in its last place, as proved below. Thus a pass on
a product $S$ of size $s$ takes magnitude and error bounds (the latter
in units) from $x$ to at most $G(x)=sx+\Delta(S)$, where $\Delta$
is zero on a trivial factor, one on a nontrivial axis and
$\Delta(S_1\times S_2)=|S_1|\Delta(S_2)+\Delta(S_1)\le s-1$
by transforming $S_2$ first. For input magnitude sums bounded by
$A,B$, put $U=G(A+1)$, $V=G(B+1)$ and $E=G(1)$.
A rounded product costs at most $1+UE+E(V+E)$ error units, so after
the reverse pass and division the error is bounded by
$D=G(1+UE+E(V+E))+1$. Work at $B_{\rm grp}+q(D)$ bits, where
$B_{\rm grp}=B_{\rm in}'+26P+124$, then round to $B_{\rm grp}$.

With $l=P+3$, $s\le2^l$. Each Laurent weight sums at most $(2K)^2$
multiples from the table in Appendix~\ref{ap:roots}, and nontrivial
roots are at distance at least $4/e$ from one. The two rows therefore
admit entry bounds $2^{5l},2^{2l}$, giving $A\le2^{6l}, B\le2^{3l}$
and $q(D)\le10l+14$. This guard covers the whole product.

For clarity, each convolution is bounded by $AB\le2^{9l}$.
Including at most $2^l$ divisors and the common-pole term gives the
looser bound $2^{11l+3}$ per channel. By the scalar rules below, packing
the channels and multiplying by a phase to $B_{\rm in}'$ bits require
at most $b=B_{\rm in}'+22l+28$ bits per channel. The stored convolutions
suffice since $b+3+q(2^l)+2\le B_{\rm grp}$, allowing the last addition,
the divisor sum and two bits for reading by rounding.
\end{proof}

\subsection{A uniform bound on precision}

\begin{lemma}\label{res:roundoff}
The preceding constructions use $O(P)$ bits per real component,
including intermediate values. The arithmetic error in the rational
part relative to the exact spread arrays is at most $1/16$.
In the correction the computed samples and their transform cost at
most $1/16$ after exact scaling. Rounding the scale factors costs
at most a further $1/16$.
\end{lemma}

\begin{proof}
\paragraph*{Scalar operations.}
At precision $B$ store $u_B(x+\mathrm i y)$ for integers $x,y$ and
$u_B=2^{-B}$. Rounding costs $u_B/\sqrt2<3u_B/4$, leaving $u_B/4$
for propagated error. Use $q(D)$ extra operand bits for an error
amplification bound $D$. For $h$ summands added exactly before rounding
take $D=h$ (three extra bits suffice for two). For a product with
operand bounds $A,C$ take $D=A+C+1$ by expanding the perturbation.
For inversion with $|z^{-1}|\le Q$, $Q\ge1$, use $D=2Q^2$ since the
perturbation is at most $|z|/2$. Divide using the conjugate and squared
modulus followed by integer rounding. Products and scaled dividends
increase widths by at most a constant factor.

\paragraph*{Active pairs.}
Write $(a,t)$ for a magnitude bound $2^a$ and a requirement of
$B+t$ input bits for $B$ output bits. For operands $(a,t),(b,v)$
with nonnegative exponents, sums use $(\max(a,b)+1,\max(t,v)+3)$,
products $(a+b,\max(t,v)+\max(a,b)+4)$ and inversion of the first
operand with inverse bound $2^b$ uses $(b,t+2b+4)$.

Put $J=\lfloor N/16\rfloor$. For $1\le i\le K$,
$(1-r^i)^{-1}\le1+N/(20i)\le J/i$ by $2\pi\eta N\ge20$
and $160K\le N$. Thus $|(1-X)^{-1}|\le J$ for $X=z_s^j$, $j\ge1$.
Either interval kernel has terms bounded by $J^2/i^2$, hence sum
at most $2J^2$ in modulus. Use $4J^2\le2^{2P-6}$ for the returned
fraction, whose analytic error is already in~\eqref{eq:interval-tolerance}.
Applying the rules to the formulas for $D_j,\dot D_j$ in
Appendix~\ref{ap:cost} and to~\eqref{eq:query-H}--\eqref{eq:query-C},
with $h=\lceil P/2\rceil$, gives
\[
\begin{array}{lrr@{\qquad}lrr}
 \text{Value}&a&t &\text{Value}&a&t\\ \hline
 X,\ X^K & 0&0 & \mathcal S_{V,p}\text{ returned} &2P-6&0\\
 W(X)&0&2 & D_j & P-4&5P-1\\
 \dot W(X)&h&2 & \dot D_j&2P-6&8P\\
 A(X)&P-4&3P-1 & \text{each channel}&5P-1&10P+h+3\\
 B(X)&2P-8&4P-1 & \text{packed term}&5P&10P+h+6 .
\end{array}
\]
Packing rotates exactly by $\mathrm i$ and adds. For $P\ge33$,
\eqref{eq:work-sharp} gives
$B_t+10P+h+6=B_w+10P+2h+11\le\praccuracy P$, as supplied by the window tables.

\paragraph*{Elementary functions.}
Compute $\pi=4(\arctan(1/2)+\arctan(1/3))$. With $k$ terms truncated
on the $2^{-2k}$ grid, each alternating sum errs by at most
$(k+2)2^{-2k}$ including its tail, giving error at most $16\cdot2^{-k}$
in $\pi$. For $\exp z$, $|z|\le32$, $\operatorname{Re}z\ge0$, at
precision $H$, set $k=3(H+80)$ and square $1+z/2^k$ repeatedly $k$
times at $2k$ bits. For $z=\pi c/d$ or $\mathrm i\pi c/d$, $|c|\le6d$,
use $k+10$ terms for $\pi$. The initial linear expression errs by at
most $3\cdot2^{-2k}$. Including the quadratic Taylor remainder and
one rounding unit gives relative error at most $2048\cdot2^{-2k}$.
This augmented error grows at most threefold per squaring by
$|(1+v)^2-1|\le(2+|v|)|v|$ for $|v|\le1$ and exact moduli at least
one. Indeed $3^k\,2048\,2^{-2k}2^{64}\le2^{-H}/4$, with
$e^{32}<2^{64}$. Final rounding thus meets the target in $O(H+1)$
operations. For other bounded arguments scale by $2^{-j}$ into the
unit disc using the sum of absolute coordinates at precision zero
plus one. Evaluate $\exp(1+z/2^j)/\exp(1)$ and undo the scaling by
$j=O(1)$ squarings. For phases $\mathrm e(a/b)$ first reduce $a$
modulo $b$, including the quadratic exponents in Bluestein's identity.

For the window tables compute $r=1/\exp(\xi)$ and obtain $r^i$ for
$0\le i\le2N$ by binary powering. Each exponent bit uses at most
two products of exact factors of modulus at most one. Since $q(3)=4$,
storing $r$ at $B+8\lceil\log_2(i+1)\rceil+2$ fractional bits suffices
for $B$ output bits, including two bits for reading by rounding.
Thus each entry takes $O(P)$ operations.

\paragraph*{Window weights.}\label{ap:weight-arithmetic}
At precision $B$ set $D=2^{B+P+6}$ and choose $u\ge0$ integral with
$|u-D\tau|\le1$ using the sine above. Starting from the identity,
multiply by $\mathcal B(X)/(1+\tau)$. In each column update the two
scaled coefficients $a,b$ of degree $i$ to
$\lfloor(Da+ub)/(D+u)\rfloor$ in the first row at $i$, and interchange
$a,b$ for the second row at $i+1$ (constant term zero).
Exact coefficients lie in $[0,1]$. Convex averaging preserves maximum
error, and approximating $\tau$ and flooring each add at most one
scaled unit. After $m=K-1$ steps the trace coefficients $v_i$ satisfy
$|v_i-Zw_i|\le4K$ for $Z=D(1+((1-\tau)/(1+\tau))^m)\ge D$.
Hence $d=\sum_i v_i$ satisfies $|d-Z|\le4N$, $d\ge16N2^B$ and
$|2^Bv_i/d-2^Bw_i|\le2^B(4K+4N)/d\le1/2$.
Nearest-integer rounding and clipping to $[0,2^B]$ suffice.
Two layers use $O(K)$ entries and $O(K^2)$ updates on $O(P+B)$ bits.

\paragraph*{Exact decisions.}
Cell membership, lattice reduction, clipping and phase rounding
use rational arithmetic. For dyadic box data find the least $b\ge0$
with $G|u|/\delta_*\le2^b$ by comparing squared norms, where $u$
is the power being inverted and $G$ is one plus the reciprocal
coefficient sum. Reuse its rounded reciprocal throughout each point
and a common binary scale for exact prefix differences.

For progression nodes clear positive denominators to compare real
algebraic integers in the field of the $(4n)$th roots of unity
(which contains twice each sine and cosine as algebraic integers).
If the conjugates of $x$ have moduli at most $U$, their product
gives $|x|\ge2^{-D}$ for nonzero $x$, with
$D=4n\lceil\log_2(U+1)\rceil=O(P)$ since $n$ is fixed and $U$
polynomial. Choose integers $v_b$ with $|v_b-2^bx|\le1$. Use the sign of
$v_3$ if $|v_3|>1$. Otherwise $x\ge0$ iff $v_{D+2}\ge-1$.
This settles the $1/4$ test, precision selection and nearest-integer
search in polynomial time in $P$ per progression record, affordable
by Appendix~\ref{sec:lookup}. For regular and leaf samples compute
at $2b+16$ bits then round to $b$, giving error at most $2^{-b}$
even at a tie. Fixed orders and one previous prefix per update
give $O(P)$ work per leaf record including elementary functions.

\paragraph*{Transform errors.}
For a length-$2^\ell$ radix-two transform, bound exact inputs by
$A\ge1$ and their errors by $2u$, with $u=2^{-B}$. Phase and butterfly
rounding errors of at most $u$ each give
\[
 E_{j+1}\le(2+u)E_j+u(2^jA+1),\qquad
 E_j\le4^j(A+1)u,\qquad
 E_j\le2^j(j+1)(A+1)u\quad(j\le B).
\]
The bounds follow by induction, using $(j+1)u\le1$ for $j<B$ in the
last one. Thus a Bluestein stage of length $J=2^m$ with input bound
$A+1$ delivers $b$ bits by using $b+q(4^m(A+2))$ and rounding.
For a whole axis set $T=J^2(A+1)$ and $C=J(T+1)$. The inverse and
two forward stages return, respectively,
\[
 H=b+2q(C+2)+2,\qquad
 G=H+q(4^m(T+2))+q(J(A+1)+J+1)+2
\]
bits. The forward output bounds $J(A+1),J$ give product bound $T$,
and the inverse output is bounded by $C$. Thus $G$ covers multiplication
and the inverse stage, and $H$ covers division by $J$ and final rotation
by the scalar rules. Two spare bits permit rounding each stored result
to the requested precision. This proves the one-unit axis guarantee
with $O(P)$ bits.

\paragraph*{Phase and scale tables.}
Generate $az^j$ using the following parameters, where $L=\log_2 M$,
$s=\log_2 Q_*$.
\[
\begin{array}{lccccc}
 &a&z&\text{length}&B&\text{working bits }H\\ \hline
 \text{Poles}&1&\mathrm e(-1/Q_*)&Q_*&B_F&B_F+s+4\\
 \text{Correction}&1&\mathrm e(-1/M)&M&B_w&B_w+L+B_0+4\\
 \text{Scaling}&1/M&1/r&N+1&B_w&B_w+L+B_0+4
\end{array}
\]
Start at exact $a$, approximate $z$ once within $\delta=2^{-H}$ and
round each multiplication at $H$ bits. The iterates satisfy
$|v_j-az^j|\le3j\delta|z|^j\le3u_B/16$ by induction, since
$|v_j|\le2|z|^j$, each step adds at most $\delta(|v_j|+1)$ to the
propagated error, and $r^{-N}\le2^{B_0}$. Round only the exported
copies to $B$ bits. The cost is linear after computing the ratios.

\paragraph*{Rational part.}
Each spread array has modulus at most $2^{12P+178}$ by the mass bound
$2^{3P+12}$, weight bound $2^{8t}$, $2t\le2^{P+6}$ and $t\le P+20$.
Thus $4^s(2^{12P+178}+1)2^{-B_F}\le2^{-P-9}$. The two transforms
together cost at most $(1+N)2^{-P-9}\le1/256$ in error.
Each $C_g$ is within $2^{-B_F}$ after rescaling by
Appendix~\ref{ap:grid}, so the divisor sum contributes at most
$N^2(2K)2^{-B_F}\le1/256$. Rounding to $B_w$ bits leaves at most $1/16$.

\paragraph*{Correction.}
Put $p=P+2$. Since $xe^{-x}\le1/e<3/8$, $\ln(2M)\le p\ln2$ and
$\ln(k/M)\le k/M$, we have $k\le(3M/(4p))\exp(pk/(2M))$ and
$\ln(2k)\le(7p/10)\exp(k/M)$. As $2\pi(2P+\proffset)\ge12p+27$,
the coefficient bound in Appendix~\ref{ap:samp} gives
\[
 \sum_{k\ge1}8k^2\ln^3(2k)\,r^k
 \le 8\left(\frac{3M}{4p}\right)^2\left(\frac{7p}{10}\right)^3
 \sum_{k\ge1}\exp(-pk/(3M))\le7M^3
\]
by $\exp(p/(3M))-1\ge p/(3M)$. Both channels and the omission error
therefore give bound $A=15M^3$ for an active sample, with input
error at most $2u_w$ by Appendix~\ref{ap:cost}. Set $G=4+3L$, so
$A+1\le2^G$. Since $L\le B_w$, the sharper transform estimate
and~\eqref{eq:places} give
$M(L+1)(A+1)2^{-B_w}\le M\,2^{-B_0}$ before scaling.
After scaling this costs at most $r^{-N}2^{-B_0}\le1/16$.
The computed transform is bounded by $M(A+1)$, so rounding the scale
factor costs at most $2^{L+G-B_w}\le1/16$. The final multiply and add
keep both sets of fractional bits until integer rounding.
\end{proof}

\section{From the arrays to a single word program}\label{ap:machine}

\paragraph*{Instructions and memory.}
Use the initial state of Section~\ref{sec:intro}. Words lie in $[0,2^w)$.
Addition, subtraction and left shift wrap modulo $2^w$. Right shift and
comparison are unsigned. The other instructions are bitwise AND, OR and XOR,
setting a register to one, reading and writing memory, branching on zero
and halting. The predicate \leanname{Fits} requires $N\le m\le2^w$,
$N<2^w$, program length at most $2^w$ and valid branch targets.
A memory access must lie in $[0,m)$.

Compile each block at its actual address and concatenate adjacent blocks.
A guard costs one zero test. A loop with $r$ iterations costs $3r+1$
instructions beyond its bodies, counting $r+1$ tests and $r$ returns
that clear register three by subtraction and branch on zero. The block
invariants track the registers and live memory, and one final halt
gives the execution relation \leanname{Runs}.

On the large branch reserve $[0,N)$ for work and output and
$[N,3N+2)$ for arithmetic tables and headers. Starting at $3N+2$,
allocate the arrays for interval queries, poles, samples, transforms
and recovery in sequence. The bounds include headers and each writer
preserves the data still needed. Copy the last $N$ words to $[0,N)$
in order. The ranges are disjoint, and the loop including initial
loads takes $9N+37$ instructions.

\paragraph*{Uniformity and word width.}
The preceding bounds give fixed $L\ge2^{32}$, $B$ and $K_0$.
With the division parameter fixed, for $N\ge L$ and any $a\ge B$
the large branch on $w=aP$ bits uses $m+9\le K_0(N+1)$ words and
at most $T(a)(N+1)P$ instructions including halt. The size and
address bounds precede the choice of $a$.

For $N<L$ use $N+1$ cells and unroll the $L$ tests $i<N$ for
$0\le i<L$, writing $F(i+1)$ to cell $i$ on success. Generate each
literal $v$ from zero and one by $v$ increments. The constants come
from enumerating the primitive tuples of Section~\ref{sec:geometry}
with $a\le L/2$, $x\le L/a$, $ax+by\le L$, and applying the five sums.
Each test extends the correct prefix to length $\min(i+1,N)$,
including the empty output at $N=0$. The prefix identity
\leanname{TableProgram.take} also covers $2^{32}\le N<L$.

Write $S$ for the length of this fixed block. The test against $L$
and the two branches, including the halt, have total length at most
$D(a+1)^3$ for a fixed $D$. A product uses $O((a+1)^2)$ digit pairs
and $O(a+1)$ instructions per shift. Division uses a fixed number
of products and loops emit their bodies once. Taking $b=D+B+4$ and
$a=8b$ gives
\[
 D(a+1)^3\le2^b(2^{3+b})^3<2^a\le2^{aP}.
\]
The code and its literals therefore fit even at the smallest input.

\paragraph*{Charging the same trace.}
With $C_0=\max\{L+8+S+1+T(a),K_0+10\}$ the two branches and the
selection test give $k\le C_0(N+1)P$ and $m+9\le C_0(N+1)$.
A nonhalting instruction costs $2w+1+\ell(u)+\ell(v)+\ell(z)$,
where $\ell(x)=\lceil\log_2(x+1)\rceil$. For memory access $u$ is the
address and $v,z$ both hold the transferred word. Halt costs $2w+1$.
Each charge is at most $6w$, proving~\eqref{eq:fourcosts} with $C=6aC_0$.
We may allocate $\min(2^w,\lfloor C(N+1)/a\rfloor-9)$ cells.
The bit-space bound ensures that this contains the original memory,
so induction on the trace preserves every access and charge.

\clearpage
\section{Formal verification and checks}\label{ap:times}
\subsection{The certified program}

The Lean~4.36 statement \leanname{Rectangles.Paper.Main} quantifies over
a fixed finite program and its execution on every input. Its proof is
\leanname{Rectangles.Paper.provedMain}.
The executable entry point is \leanname{TableProgram.run}.
Theorem \leanname{TableProgram.same} gives equality with the source
algorithm on every input. The further theorem
\leanname{TableProgram.certified} relates that array to the finite
constants and the final machine memory.
The two main proofs use only \leanname{propext}, \leanname{Classical.choice}
and \leanname{Quot.sound}. The \href{https://github.com/flykiller/lattice-rectangles-all-values-nlogn/blob/cf12bbece6f09b210ba0043fb76b88303b59e39f/README.md}{repository README}
gives the build commands and axiom checks. The accompanying file
\leanname{PROOFS.md} indexes the Lean sources by appendix, with links
to revision \href{https://github.com/flykiller/lattice-rectangles-all-values-nlogn/tree/cf12bbece6f09b210ba0043fb76b88303b59e39f}{\leanname{cf12bbec}}.

The separate interval program accepts repeated queries in arbitrary order.
For either weight, $N^{23}|e_A|^8,N^{19}|e_B|^8\le C_q$ when $N\ge2^{32}$.
It returns four zeros for $2^{32}\le N<L_q$, with $C_q$ covering that finite range,
and meets~\eqref{eq:interval-tolerance} for $N\ge L_q$.
The table program uses exact prefixes below $L$ and the sharper bound
for $N\ge L$.

\paragraph*{Independent check.}
Let $d_n(c,\ell)$ count unoriented segments with distinct endpoints,
doubled midpoint $c$ and squared length $\ell$. Two different segments
in a class bisect each other and have equal length, so they are
the diagonals of a unique rectangle. The converse is immediate, giving
\[
  F(n)=\sum_{c,\ell}\binom{d_n(c,\ell)}{2}.
\]
This check of the finite branch agreed with every entry through
$N=1000$, including $F(1000)=1\,156\,071\,168\,968$.

\subsection{Scale of the constants}\label{ap:example}
At $N=2^{32}$ the fast source branch has $P=33$, $K=65536$, $R=16$,
$M=2^{33}$ and $U=82$. Each root updates $90$ positions in each of two
arrays of length $2^{34}$. The table gives fractional bits per
component, before signs, integer parts and intermediate products.

\begin{center}
\begin{tabular}{@{}lrr@{\qquad}lrr@{}}
\toprule
Quantity & Symbol & Bits & Quantity & Symbol & Bits\\
\midrule
Inversion & $B_0$ & 73 & Leaf entries & $B_\ell+1$ & 464\\
Sample & $B_w$ & 182 & Regular samples & $\lg^+((2R)^n n)$ & 647\\
Stored term & $B_t$ & 204 & Row prefixes & $B_{\rm row}$ & 754\\
Far accuracy & $B_c$ & 293 & Pole transforms & $B_F$ & 685\\
Node accuracy & $B_n$ & 447 & Spread inputs & $B_{\rm in}'$ & 1416\\
Window accuracy & $gP$ & 594 & Group outputs & $B_{\rm grp}$ & 2398\\
\bottomrule
\end{tabular}
\end{center}

The largest precision illustrates the size of the constants.
With $v=229$, $g_{\rm box}=19$ and $h_0=413\,080$,
Appendix~\ref{sec:lookup} gives $B_{\rm box}=1\,240\,129$
fractional bits per component. The tests at $N=1000$ exercise
only the finite branch. \leanname{PROOFS.md} gives the remaining
dimensions and the independent counting procedure.

\end{document}